\documentclass[letterpaper,journal,twoside]{IEEEtran}
\usepackage{amsmath,amsfonts,amssymb,amsthm,mathtools,bm}
\usepackage{array,booktabs,graphicx,microtype,stfloats,multirow}
\usepackage{float}
\microtypesetup{protrusion=false}
\usepackage[nobreak]{cite}
\usepackage[caption=false,font=footnotesize,labelfont=rm,textfont=rm]{subfig}
\usepackage{xcolor,tikz}
\usetikzlibrary{arrows.meta,positioning,calc}
\usepackage[hidelinks]{hyperref}
\newtheorem{theorem}{Theorem}

\newtheorem{proposition}[theorem]{Proposition}
\newtheorem{corollary}[theorem]{Corollary}
\theoremstyle{remark}

\newcommand{\E}{\mathbb{E}}
\newcommand{\Prb}{\mathbb{P}}
\newcommand{\EbNzero}{\mathrm E_{\mathrm b}/\mathrm N_0}
\newcommand{\revcolor}{\ifdefined\ReviewCopy\color{blue}\else\color{black}\fi}

\newcolumntype{C}[1]{>{\centering\arraybackslash}m{#1}}
\AtBeginDocument{\binoppenalty=700\relpenalty=500}
\begin{document}
\raggedbottom
\setlength{\abovedisplayskip}{6pt plus 2pt minus 1pt}
\setlength{\belowdisplayskip}{6pt plus 2pt minus 1pt}
\setlength{\textfloatsep}{8pt plus 2pt minus 2pt}
\setlength{\dbltextfloatsep}{8pt plus 2pt minus 2pt}
\setlength{\dblfloatsep}{5pt plus 1pt minus 1pt}
\title{From Learned Rankings to Certified Block Error Rates in Polar Ordered-Statistics Decoding}
\author{Hongzhi Zhu,~ 
        Wei Xu,~\IEEEmembership{Fellow,~IEEE,}~
        and Xiaohu You,~\IEEEmembership{Fellow,~IEEE}
%
\thanks{H. Zhu is with the National Mobile Communications Research Laboratory~\mbox{(NCRL)}, Southeast University, Nanjing, 210096, and the Purple Mountain Laboratories, Nanjing, 210096, China (email: hz\_zhu@seu.edu.cn).}%
\thanks{W. Xu and X. You are with the National Mobile Communications Research Laboratory~\mbox{(NCRL)}, Southeast University, Nanjing, 210096, China, and the Purple Mountain Laboratories, Nanjing, 210096, China (email: \{wxu, xhyu\}@seu.edu.cn). X. You is also the corresponding author of this paper.}
}
\maketitle
{\revcolor
\begin{abstract}
With a limited search budget, polar ordered-statistics decoding reaches only part of the codebook. How does training change the words it can reach? Each basis flip needed to reach a majority-posterior maximum-likelihood (ML) word incurs excess bit cross-entropy on a distinct pair of positions. Channel posteriors and ML risk set a budget for the mean loss compatible with the selected basis. Meeting it guarantees a target block error rate~(BLER) relative to ML. For one length-128 training run, scoring every word in the allowed dictionary retains over half the screened BLER gain throughout the final fitting tolerance, tested at one operating point each on additive white Gaussian noise~(AWGN) and Rayleigh fading. A separate certificate pairs frozen-family error bounds with physical ML errors on independent test blocks. At five half-rate operating points, the ratio of decoder BLER to ML BLER at the same signal-to-noise ratio is at most 0.39~dB with joint 99\% confidence. Scoring every word in the conventional magnitude dictionary misses this target at both length-128 AWGN comparisons. With fixed noise variance and known block gain, the ratio stays within 0.111~dB throughout a 3~dB range of mean Rayleigh power with separate joint 99.3\% confidence.
\end{abstract}
\section{Introduction}
Polar ordered-statistics decoding (OSD) flips hard decisions on a reliable basis and scores the resulting words. With the number of complete scores fixed, changing the basis can reach a more likely word. How much of the block error rate~(BLER) gain during training comes from this change? Can we certify the ratio of decoder BLER to maximum-likelihood~(ML) BLER at the same signal-to-noise ratio (SNR)? We study these questions on additive white Gaussian noise (AWGN) and Rayleigh channels.

\subsection{Related Work}
OSD re-encodes independent-column flips~\cite{fossorier1995,alnawayseh2012}. Learned ranks or flip patterns refine low-density parity-check decoding~\cite{li2023deep,li2023impact}, and polar belief propagation (BP) supplies ranks~\cite{mogilevsky2021}. We compare bit/check cross-attention~\cite{choukroun2022,park2025} with successive cancellation (SC) and successive cancellation list~(SCL) receivers~\cite{arikan2009,tal2015}.

Surrogate loss bounds prediction and ranking risk~\cite{bartlett2006,bach2017structure,agarwal2014ranking}. OSD bounds relate ML error to transmitted-word absence~\cite{wu2007ordered,yue2021revisit,yue2022linear}. Hard-error tails govern sufficient order for conventional magnitude ranks~\cite{yue2025guesswork} and admit counting after neural refinement~\cite{li2026hybrid}. We link bit-prediction loss to ML-word inclusion by pairing each required flip of a majority-posterior word with a distinct exchangeable coordinate~\cite{brualdi1969bases}.

Partial weights prune candidates~\cite{ma2024guessing}, and soft-output SCL estimates omitted mass~\cite{yuan2025soscl}. For a frozen ranking we bound which words a fitted screening rule can return and check whether a legal rival beats the transmitted word. Convex enclosures~\cite{nesterov2004,ndiaye2017} and simultaneous tests~\cite{angelopoulos2025ltt} convert those observations into a BLER guarantee across screening coefficients. Trellis inference~\cite{forney1994trellis,bahl1974optimal} checks the loss budget.

\subsection{Contributions}
The main contributions are:
\begin{itemize}
\item For a majority-posterior ML word, each required basis flip incurs excess bit cross-entropy on a distinct pair of positions. Training fits labeled bit errors. Offline bit posteriors then give the minimum excess loss compatible with the selected basis. On the length-64 Rayleigh link this loss meets the budget for a 1.761~dB gap with at least 98.01\% joint confidence.
\item For two checkpoints of one run, we measure the share of their screened BLER gain due to excluding the more likely output from the other dictionary. A second test compares the exhaustive gain with the screened gain across fitted coefficients.
\item With the ranking network and dictionary rule fixed, error flags paired with physical ML on independent blocks bound BLER for every screening coefficient within fitting tolerance. The certificate covers a continuous range of mean Rayleigh powers and quantifies the excess BLER removed relative to the exhaustive conventional magnitude dictionary.
\end{itemize}
\subsection{Paper Outline}
Section~\ref{sec:system} defines the receiver. Section~\ref{sec:training} relates ranking loss to reachable codewords. Section~\ref{sec:risk} certifies frozen-family BLER. Sections~\ref{sec:exp} and~\ref{sec:conclusion} present the results and conclusions.

\subsection{Notations}
Indices start at zero. $\mathbf I$ is the identity matrix and $:$ selects all rows or columns of a matrix. $\|\cdot\|_1,\|\cdot\|_\infty$ sum or maximize absolute components. $\mathrm{T}$ denotes transpose, $\mathbb{I}_{\mathcal A}$ the indicator of event $\mathcal A$, $x_+=\max(x,0)$, $\Prb,\E$ probability and expectation, $\oplus,\otimes$ binary addition and Kronecker product, $\log$ natural logarithm, $Q$ the Gaussian upper tail and $\operatorname{fl}$ rounding. Superscripts $-,+$ denote interval endpoints.
}
{\revcolor
\section{Channel and Receiver}\label{sec:system}
For each block the network selects a basis. Allowed flips determine the reachable words, and screening selects those scored by full likelihood.
\subsection{Polar Coded System Model}
The block length $N$ and the number of information bits $K$ fix the common codebook. Filter the 3rd Generation Partnership Project reliability sequence~\cite[Table~5.3.1.2-1]{etsi38212v1760} to indices below $N=2^\nu\le1024$. Its last $K$ indices $\mathcal J$ carry uniform bits $\bm u$ in increasing index order, and the remaining bits are frozen. Over the binary field put $\mathbf B=\mathbf F^{\otimes\nu}$, $\mathbf F=[\begin{smallmatrix}1&0\\1&1\end{smallmatrix}]$. The natural-order generator and check matrices are $\mathbf B_{\mathcal J,:}$ and $(\mathbf B_{:,\mathcal J^c})^{\mathrm{T}}$. Their product after transposing the check is zero since $\mathbf B^2=\mathbf I$. Row-reduce the check from bit-reversed column order (first nonzero pivot, defer dependent columns). Use the final column order for $\mathbf G,\mathbf H$ and observations. SC and SCL use natural order. All codes are unpunctured without a cyclic redundancy check.

Transmit $\bm c=\bm u\mathbf G$ in independent blocks. The receiver observes $y_i=h(1-2c_i)+n_i$ with independent zero-mean Gaussian noise $n_i$ and knows the gain $h$ and variance $\sigma_{\rm n}^2$. The gain is one on the AWGN channel. One Rayleigh gain spans each block, with $\E h^2=1$. Reported Rayleigh SNRs are averaged over this gain. For bit energy $\mathrm E_{\mathrm b}$ and noise spectral density $\mathrm N_0$, unit symbol energy gives $\EbNzero=1/[2(K/N)\sigma_{\rm n}^2]$. For $\bm Y=(\bm y,h)$ the log-likelihood ratios~(LLRs) $L_i=2hy_i/\sigma_{\rm n}^2$ give cost $m_{\bm Y}(\bm v)=\sum_i L_iv_i$ and relative likelihood $\ell_{\bm v}=\exp(-m_{\bm Y}(\bm v))$. For a decoder $d$ mapping $\bm Y$ to a codeword and a random transmitted word $\bm C$, its BLER is $R(d)=\Prb\{d(\bm Y)\ne\bm C\}$. Physical ML attains the minimum $R_{\rm ML}$.

\subsection{From bit reliability estimates to a codeword basis}
Conventional OSD forms the hard decision $r_i=\mathbb{I}_{\{L_i<0\}}$ at each coordinate and uses channel reliability to select $K$ independent generator columns~\cite{fossorier1995}. Our ranker adapts the cross-attention message-passing Transformer (CrossMPT)~\cite{park2025}. It takes $N$ LLR magnitudes and $N-K$ signed syndrome entries and outputs one correction $f_i$ per codeword position. The corrected score $q_i$ estimates the log odds that $r_i$ is correct,
\begin{equation}
 q_i=|L_i|+f_i\bigl(|\bm L|/4,\bm s\bigr),
 \qquad \bm s=\bm 1-2\bigl(\bm r\mathbf H^{\mathrm{T}}\bmod 2\bigr).
 \label{eq:score}
\end{equation}
Bit and check embeddings are scaled by their magnitudes and syndrome signs, respectively, with $s_j=+1$ for a satisfied check. Six width-128 layers with eight heads update bit then check embeddings.

All-zero training exploits codeword symmetry. Conditional on magnitudes and syndrome $\bm s_0=\bm r\mathbf H^{\mathrm{T}}\bmod 2$, the posterior of hard errors $\bm e=\bm r\oplus\bm C$ is proportional to $\mathbb{I}_{\{\bm e\mathbf H^{\mathrm{T}}=\bm s_0\bmod 2\}}\exp(-\sum_i|L_i|e_i)$. Codeword translation preserves magnitudes, syndrome and this law. Zero-word AWGN training thus fits $(1+\exp q_i)^{-1}$ under uniform messages. Zero correction recovers conventional magnitude ranking.

Scan the $N$ columns of $\mathbf G$ by decreasing reliability, breaking ties by increasing codeword index and retaining each rank-increasing column. Let $i_0,\ldots,i_{K-1}$ be the selected indices and $\mathcal I$ their set. Use selection order for $\mathbf G_{\mathcal I}$ and $\bm r_{\mathcal I}$. The $K$-by-$N$ re-encoding matrix $\mathbf A=\mathbf G_{\mathcal I}^{-1}\mathbf G$ maps the basis decisions to the center word $\bm c_0=\bm r_{\mathcal I}\mathbf A$. Column $i_\ell$ has its only one in row $\ell$. A flip pattern $\mathcal E\subseteq\{0,\ldots,K-1\}$ lists the positions to flip in this ordered basis. Flipping codeword coordinates $i_\ell$ for $\ell\in\mathcal E$ gives
\begin{equation}
 \bm c_{\mathcal E}=\bm c_0\mathbin{\oplus}
 \bigoplus_{\ell\in\mathcal E}\bm a_\ell ,
 \label{eq:reencode}
\end{equation}
where $\bm a_\ell$ is row $\ell$ of $\mathbf A$. For a candidate $\bm v$, its unique flip pattern consists of the ranks $\ell$ with $r_{i_\ell}\ne v_{i_\ell}$. Allowed patterns give dictionary $\mathcal D(\bm Y)$, screened words give list $\mathcal L(\bm Y)$, and $d(\bm Y)$ wins complete scoring.

\subsection{Assigning a finite candidate budget}
We set a common budget by counting the center, all singles and doubles touching any of $r$ basis positions. Their count fixes the complete-score budget
\begin{equation}
 M_r=1+K+\binom K2-\binom{K-r}2 .
\label{eq:score-budget}
\end{equation}
For $(64,32)$, $(128,64)$, $(64,48)$ and $(128,96)$, development gave $r=2,16,8,16$ and budgets of 94, 953, 397 and 1497 complete scores, respectively. All rankings share each code's budget.

Each list contains the center and all singles. For $(64,32)$, $(64,48)$ and $(128,96)$, pre-score all $\binom K2$ basis pairs (496, 1,128 and 4,560) and keep 61, 348 and 1,400, respectively. For $(128,64)$, keep 888 of 13,164 optional patterns. Start with all pairs in basis order. For every ranking, including BP, sort basis positions by increasing channel $|L_i|$ with basis-order ties. Append triples on the weakest 24, fours then fives on the weakest 16, then remaining triples on the weakest 32. Enumerate each group lexicographically in its defining order. Earlier patterns win pre-score ties. Appendix~\ref{app:training} gives the design choice.

For each optional flip pattern $\mathcal E$, pre-score its codeword $\bm c_{\mathcal E}$. The cost change from $\bm c_0$ is $a_{\mathcal E}$ on the basis and $b_{\mathcal E}$ on the $\min(8,N-K)$ strongest nonbasis magnitudes (ties by increasing permuted index). At a selected codeword position $i\in\mathcal I$, the flip costs $|L_i|$ with channel hard decisions and $(1-2c_{0,i})L_i$ with BP hard decisions. The coefficient $t$ weights the off-basis evidence. Rank by $a_{\mathcal E}+t b_{\mathcal E}$ ($t=1$ gives truncated physical cost), then minimize full cost with smallest-message ties.

Polar BP is included as a code-aware baseline~\cite{mogilevsky2021}. Each sweep passes channel messages leftward and priors rightward. For input LLRs $x,y$, box-plus adds $\phi(x+y)-\phi(x-y)$ to $\operatorname{sgn}(x)\operatorname{sgn}(y)\min(|x|,|y|)$, where $\phi(z)=\log(1+\exp(-|z|))$ is evaluated with $\operatorname{log1p}$. Frozen priors start at $+50$, interior messages at zero. Among three and ten undamped sweeps without clipping, AWGN development blocks selected three for each half-rate code by block errors, list misses, then sweep count. With $L_i^{\rm BP}$ the channel LLR plus the final outward message, original-sign BP ranks $(1-2r_i)L_i^{\rm BP}$ using channel decisions. Updated-sign BP ranks $|L_i^{\rm BP}|$ using BP decisions.

SCL-8 keeps eight paths, adding $\log(1+\exp(-(1-2b)L))$ for bit $b$ at LLR $L$, including frozen zeros. Prior path order then bit zero break ties.

}
{\revcolor
\section{From a Trained Ranking to Reachable Codewords}\label{sec:training}
\subsection{When a learned ordering puts the ML word in the list}
To bound the loss of excluding an ML word, fix a checkpoint. At observation $\bm Y$, let $\bm c^*$ be an ML word with posterior mass $u$. The conditional error probability $p_i=\Prb(r_i\ne C_i\mid \bm Y)$ of hard bit $r_i$ is predicted as $z_i=(1+\exp q_i)^{-1}$. The block's excess bit cross-entropy is
\begin{equation}
 D(\bm Y)=\sum_{i=0}^{N-1} \operatorname{KL}\!\left(\mathrm{Ber}(p_i)\,\Vert\,\mathrm{Ber}(z_i)\right).
\label{eq:bit-excess}
\end{equation}
Here $\operatorname{KL}$ denotes Kullback--Leibler divergence and $\mathrm{Ber}(p)$ a Bernoulli law. With binary entropy $h_2(v)=-v\log v-(1-v)\log(1-v)$, mean test cross-entropy equals $\E\sum_i h_2(p_i)+\E D(\bm Y)$. Use the channel hard decisions $\bm r$, a full-rank binary generator, uniform messages and a matched additive metric.

To count the flips needed to reach $\bm c^*$, let $\mathcal A=\{i:r_i=c_i^*\}$ among the $N$ codeword positions. Its complement $\mathcal A^c$ contains the disagreements. Within the basis, precisely the ranks $\mathcal R=\{\ell:i_\ell\in\mathcal A^c\}$ must flip. Write $m=|\mathcal R|$.

\begin{theorem}[Cross-entropy cost of missing a likely ML word]\label{th:basis}
Assume $u>1/2$ throughout this theorem. With channel hard decisions and a minimum-weight basis for $z_i$, the $m$ required flips satisfy
\begin{equation}
 D(\bm Y)\ge 2m[\log 2-h_2(u)].\label{eq:basisprice}
\end{equation}
If the list retains every pattern with at most $j$ basis flips, then $D(\bm Y)<2(j+1)[\log2-h_2(u)]$ guarantees that $\bm c^*$ is in the list. Exact likelihood selection then returns the unique ML word $\bm c^*$.
\end{theorem}
\begin{proof}
For $m=0$ the center equals $\bm c^*$ and $D(\bm Y)\ge0$. For $m>0$, pair each required flip with a distinct agreement. The columns of $\mathbf G$ indexed by $\mathcal A$ span the message space: otherwise a nonzero codeword would be supported on $\mathcal A^c$. Adding it to $\bm c^*$ flips only disagreements and yields a word of no higher cost, contradicting uniqueness.

In basis coordinates, left multiplication by $\mathbf G_{\mathcal I}^{-1}$ preserves rank. Thus $\mathbf A_{:,\mathcal A}$ has $K$ independent rows and its $\mathcal R$ rows have rank $m$. Each row represents a selected position $i=i_\ell$ with $r_i\ne c_i^*$. Each column represents a position $e\in\mathcal A$ with $r_e=c_e^*$. A nonsingular $m$-column minor has a nonzero determinant term pairing each row $\ell$ with a distinct $e$ for which $A_{\ell,e}=1$. Selected columns in $\mathcal A$ are unit vectors with their one outside $\mathcal R$, so each paired $e$ lies outside $\mathcal I$. Replacing column $i_\ell$ of the identity submatrix $\mathbf A_{:,\mathcal I}$ by column $e$ therefore preserves rank. Since the greedy basis minimizes total predicted error weight, $z_i\le z_e$ for every such exchange.

The ML word alone gives $p_i\ge u$ and $p_e\le1-u$. Under $z_i\le z_e$, the two KL terms are minimized at $z_i=z_e=(p_i+p_e)/2$. Their sum there is $2h_2((p_i+p_e)/2)-h_2(p_i)-h_2(p_e)$. Since $h_2'$ decreases, the sum increases with $p_i$ and decreases with $p_e$. Setting $p_i=u$, $p_e=1-u$ and summing the disjoint pairs gives~\eqref{eq:basisprice}. Flipping $\mathcal R$ re-encodes to $\bm c^*$.

\end{proof}
Keeping the center and all singles gives $j=1$. The deployment allowance below accounts for rounded scores.

The uniform per-flip coefficient in~\eqref{eq:basisprice} is sharp as $u\to1$ on any fixed code with two distinct bases. Take such bases $\mathcal I,\mathcal A_0$ having $m=|\mathcal I\setminus\mathcal A_0|\ge1$. Use LLR $T$ on $\mathcal A_0$, $-1$ elsewhere. Every nonzero word costs at least $T-(N-K)$, so zero has mass $u\to1$ exponentially. Set predicted errors to $1/T,1/2-1/T,1/2+1/T,1-1/T$ on the intersection, $\mathcal I\setminus\mathcal A_0$, $\mathcal A_0\setminus\mathcal I$, and the complement. For large $T$ the greedy basis is $\mathcal I$ and order $m-1$ misses zero. Each exchanged column costs KL tending to $\log2$, all other costs vanish since $(1-u)\log T\to0$. The ratio in~\eqref{eq:basisprice} tends to one.

Averaging the sharp per-flip cost gives a population upper bound.
\begin{corollary}[Bit-prediction accuracy for a target BLER factor]\label{cor:bitML}
Under the basis and hard decisions of Theorem~\ref{th:basis}, suppose the list keeps all patterns up to order $j$ and selects a word by matched likelihood. Let $\bar D=\E D(\bm Y)$ on the test channel and assume $R_{\rm ML}>0$. Exact bit probabilities guarantee $R(d)\le2R_{\rm ML}$. For any $\rho>2$, the receiver achieves $R(d)\le\rho R_{\rm ML}$ whenever
\begin{equation}
 \frac{\bar D}{(j+1)R_{\rm ML}}\le 2\rho[\log 2-h_2(1/\rho)].\label{eq:population-basis}
\end{equation}
\end{corollary}
\begin{proof}
Given $\bm Y$, denote the conditional error probabilities of the list and ML decoders by $e_d$ and $e_{\rm ML}=1-u$, respectively. To average the flip cost, use $f(v)=\log2-h_2(\min\{v,1/2\})$. This function is convex since its derivative increases to zero and then stays zero. We claim $D(\bm Y)\ge2(j+1)e_d f(e_{\rm ML}/e_d)$, taking the product as zero when $e_d=0$. For $e_d\le2e_{\rm ML}$ the right side vanishes. Otherwise $u>1/2$ and the list misses the unique mode, since inclusion gives $e_d=e_{\rm ML}$. Theorem~\ref{th:basis} then gives $D(\bm Y)\ge2(j+1)f(e_{\rm ML})$. As $e_d\le1$ and $f$ is nonnegative and nonincreasing, $f(e_{\rm ML})\ge e_d f(e_{\rm ML}/e_d)$.

Under weights $e_d/R(d)$, the mean of $e_{\rm ML}/e_d$ is $R_{\rm ML}/R(d)$ since $0\le e_{\rm ML}\le e_d$. Jensen's inequality yields $\bar D/(j+1)\ge2R(d)f(R_{\rm ML}/R(d))$. Zero excess gives $R(d)\le2R_{\rm ML}$. Since $x f(1/x)$ increases strictly for $x>2$, \eqref{eq:population-basis} follows.\qedhere
\end{proof}
With exact bit probabilities and $u>1/2$, agreement columns come first and span, so the center is ML. A target gap $\delta_{\rm dB}$ corresponds to $\rho=10^{\delta_{\rm dB}/10}$.

Exact bit probabilities can still exclude the ML word when its posterior mass is below one half. To exhibit this in a polar code, take $(32,8)$ with natural information indices $15,22,23,27,28,29,30,31$ and natural LLRs $\log(5/4)$ times
\begin{equation}
\begin{array}{rrrrrrrr}
-6&-3&1&-3&-1&3&-5&4\\
4&-4&-1&-1&4&3&-3&5\\
-2&-2&2&-6&-1&-5&5&5\\
-3&4&2&6&4&-2&5&6 .
\end{array}
\label{eq:counterexample-llrs}
\end{equation}
Among the 256 words, the unique mode has posterior mass 0.063223. Exact $p_i$ select $(31,21,28,0,27,6,15,9)$ with three selected positions where the channel hard decisions differ from the ML word. The highest posterior mass in the order-two list is 0.050578, giving conditional excess error 0.012645. The basis $(5,6,7,8,9,10,12,16)$ centers the mode. Adjacent sorted bit-error probabilities differ by $>9.69\times 10^{-5}$, so the strict gap persists on an open LLR neighborhood. Given any gain $h>0$, the Gaussian noise gives this neighborhood positive probability. Thus this order-two list has strictly higher BLER than ML at every finite positive SNR on both channels.

Predictions selecting the same basis give identical mandatory words. Its BLER test can therefore use the least loss compatible with this basis. Define the \emph{basis-compatible loss} $D_{\mathcal I}(\bm Y)$ as the minimum of the sum in \eqref{eq:bit-excess} over weights $w_i\in[0,1]$ substituted for $z_i$, subject to $\mathcal I$ being a minimum-weight basis. The actual predictions are feasible, so $D_{\mathcal I}(\bm Y)\le D(\bm Y)$. Compute this loss offline. The constraint is equivalent to $w_i\le w_e$ for every valid replacement of $i\in\mathcal I$ by $e\notin\mathcal I$.

Necessity follows by comparing one exchange. For sufficiency, pair the columns absent from a competing basis with distinct replacements from it as above, then sum their weights~\cite{brualdi1969bases}. For ties, mix a finite-loss minimizer with weights $1/4$ inside and $3/4$ outside. The mixture selects $\mathcal I$ uniquely and its loss tends to the minimum as the mixing weight vanishes, even for deterministic bits. Equations~\eqref{eq:basisprice}--\eqref{eq:population-basis} thus hold for $D_{\mathcal I}$. The resulting isotonic regression gives $D_{\mathcal I}$~\cite{ayer1955,jordan2022isotonic}. For finite numerical evaluation, clipping to $[\zeta,1-\zeta]$, $0<\zeta<1/2$, preserves order and at least $1-\zeta$ times each original outcome probability. It adds at most $-N\log(1-\zeta)$ nats/block, attained for deterministic endpoint optima.

A channel-specific BLER target requires a lower bound on the loss of missing all modes. If several words maximize the posterior, choose one agreeing with $\bm r$ at the most codeword positions and form $\mathcal A$ for that word. A miss yields $j+1$ disjoint pairs $(i,e)\in\mathcal A^c\times\mathcal A$. For $x=p_i$ and $y=p_e$, the loss per pair is at least $J_2(x,y)=2h_2((x+y)/2)-h_2(x)-h_2(y)$ for $x>y$ and zero otherwise.
Let $\mathcal S\subseteq\mathcal A^c$ and $\mathcal T\subseteq\mathcal A$ each have $j+1$ elements. Minimizing over these sets and bijections $\pi:\mathcal S\to\mathcal T$ gives
\begin{equation}
 \Gamma(\bm Y)=\min_{\mathcal S,\mathcal T,\pi}
       \sum_{i\in\mathcal S}J_2(p_i,p_{\pi(i)}).
\label{eq:miss-price}
\end{equation}
Set $\Gamma=\infty$ if no matching exists or $j\ge K$. Even at a tie, $\mathbf G_{:,\mathcal A}$ has rank $K$: a nonzero word supported on $\mathcal A^c$ would improve the likelihood or give a tied mode with more hard-decision agreements. Since~\eqref{eq:miss-price} allows all cross-pairs, the actual exchanges on a miss cost at least $\Gamma$. For $u>1/2$, each pair has $x\ge u$ and $y\le1-u$. By monotonicity, $J_2(x,y)\ge J_2(u,1-u)=2[\log2-h_2(u)]$. Every feasible matching has $j+1$ pairs, so its minimum dominates the modal price. For $u\le1/2$ the modal price is zero.

To compute $\Gamma$, pair the $j+1$ smallest $p_i$ in $\mathcal A^c$ with the $j+1$ largest in $\mathcal A$, both in increasing order. Uncrossing cannot increase cost because $\partial_xJ_2=h_2'((x+y)/2)-h_2'(x)$ decreases with $y$ up to $x$ and remains zero thereafter. Continuity includes endpoints.

\begin{corollary}[Loss budget on a specified channel]\label{cor:channelbudget}
With channel hard decisions and a predicted minimum-weight basis, score all words within $j$ flips and select by matched likelihood. Let $p_{\rm M}$ be their largest posterior mass. For $D'=D_{\mathcal I}$ or $D$ and any $\lambda>0$,
\begin{align}
 R(d)-R_{\rm ML} &\le \E[u-p_{\rm M}] \nonumber\\
 &\le \E\big[u\,\mathbb{I}_{\{D'\ge \Gamma,\ \Gamma<\infty\}}\big] \nonumber\\
 &\le \lambda\E D' + \E (u-\lambda \Gamma)_+ .\label{eq:channelbudget}
\end{align}
Here $(v)_+=\max(v,0)$ and $(u-\lambda\infty)_+=0$.
\end{corollary}
\begin{proof}
The returned word has posterior mass at least $p_{\rm M}$. If $p_{\rm M}<u$, the miss requires $\Gamma<\infty$ and $D'\ge D_{\mathcal I}\ge\Gamma$. Thus the indicator in~\eqref{eq:channelbudget} covers every miss for either loss. Wherever the indicator is one, $\lambda D'+(u-\lambda\Gamma)_+\ge u$. Elsewhere its contribution is zero and the bound is nonnegative. Taking expectations gives the result.
\end{proof}
The three bounds use successively less information: the best mandatory posterior on each block, its exchange test, or mean loss alone. For a target $\rho>1$, the mean-loss budget is $[(\rho-1)R_{\rm ML}-\E(u-\lambda\Gamma)_+]/\lambda$ nats/block. All rankings using channel hard decisions and matched scoring share it at fixed code, channel, $j$ and $\lambda$.

\emph{How large can the loss budget be?}
If mean basis-compatible loss exceeds the budget for every multiplier, only the last criterion in~\eqref{eq:channelbudget} is excluded. The two blockwise bounds can still meet the target.
Write $\Delta_R=(\rho-1)R_{\rm ML}$ for the allowed excess BLER and put $v=1/\lambda$. The maximum budget is $\sup_{v>0}\{v\Delta_R-\E(vu-\Gamma)_+\}$. For any measurable weight $0\le\omega(\bm Y)\le1$ vanishing at infinite prices, $(vu-\Gamma)_+\ge\omega(vu-\Gamma)$. Thus $\E[\omega u]\ge\Delta_R$ bounds the budget above by $\E[\omega\Gamma]$ for \emph{all} multipliers (take $0\cdot\infty=0$). The tightest such ceiling weights the blocks with the smallest loss per unit of modal mass first, in increasing $\Gamma/u$. If $0<\Delta_R<\E[u\mathbb{I}_{\{\Gamma<\infty\}}]$, let $v_*$ be the first threshold accumulating $u$-weighted mass $\Delta_R$. Choose $\omega=1$ below it, zero above it and mix at equality to attain $\E[\omega u]=\Delta_R$. Then $(v_*u-\Gamma)_+=\omega(v_*u-\Gamma)$ pointwise, attaining the supremum by continuity if $v_*=0$.

To apply the bound after rounding, on event $\mathcal F$ suppose the implemented hard decisions coincide with the physical channel decisions at all $N$ positions and complete cost differences have error at most $g(\bm Y)$. The rounded winner retains at least $\exp(-g)$ of the best list posterior. Add at most $\epsilon_{\rm dep}=\Prb(\mathcal F^c)+\E[\mathbb{I}_{\mathcal F}(1-\exp(-g))]$ to \eqref{eq:channelbudget} for $D_{\mathcal I}$.
On $\mathcal F$, an upper bound on $D_{\mathcal I}$ below a lower bound on $\Gamma$, or an infeasible matching, certifies mode inclusion and excess at most $g$. Otherwise use $u$.

For the mandatory-word bound, $\Delta\ge\log(u/p_{\rm M})$ bounds deployed excess on $\mathcal F$ by $u[1-\exp(-g-\Delta)]$. If a mode is mandatory, set $\Delta=0$ and use $\min(u,g)$.

To evaluate the budget for Polar$(64,32)$, a syndrome trellis computes the ML word and bit posteriors. Process positions in bit-reversed order. At check column $\bm h_i$, bit $\xi_i$ takes the partial syndrome $\bm t$ to $\bm t\oplus\xi_i\bm h_i$ in the remaining span. Zero-to-zero paths give all legal words (at most 512 states/cut). At stored LLRs $\widehat{\bm L}$ keep the two cheapest distinct prefixes per state with edge cost $\kappa_i=|\widehat L_i|\mathbb{I}_{\{\xi_i\ne r_i\}}$ in exact dyadic arithmetic. A terminal lead above $\epsilon\ge\|\widehat{\bm L}-\bm L\|_1$ certifies the mode.

For $p_i$, first verify $\epsilon=0$ or $\min_i|\widehat L_i|>\epsilon$, fixing the hard decisions. Sum forward mass times $\exp(-\kappa_i)$ times backward mass, starting at unit mass. Let $Z_1,Z_0$ be the masses of paths with $\xi_i\ne r_i$ and $\xi_i=r_i$. For $u$, use the verified mode and its first-departure alternatives. For fixed path sets the LLR perturbation changes their odds by at most $k=\exp(\epsilon)$ in either direction. The lower endpoint $Z_1/(Z_1+kZ_0)$ and the upper endpoint $kZ_1/(kZ_1+Z_0)$ enclose each physical probability in \eqref{eq:channelbudget}.

\subsection{Which screening coefficients qualify after fitting?}\label{sec:fit}
With the ranking in \eqref{eq:score} frozen, let $d_t(\bm Y)$ return the winning codeword at screening coefficient $t$. Coefficients qualify by their empirical loss on a fixed sample of $n_{\rm fit}\ge1$ independent AWGN blocks with exactly two wrong basis decisions. Their ranks give the target pair $\mathcal E_i^\star$ on block $i$, using channel signs for attention and BP decisions for updated-sign BP. Given scores $s_{i,\mathcal E}(t)=a_{i,\mathcal E}+tb_{i,\mathcal E}$ for pairs $\mathcal E$, minimize
\begin{equation}
 J(t)=\frac{t^2}{200}+\frac{1}{n_{\rm fit}}\sum_{i=1}^{n_{\rm fit}} \log\sum_{\mathcal E\in\mathcal P_2}
 \mathrm e^{s_{i,\mathcal E_i^\star}(t)-s_{i,\mathcal E}(t)}
. \label{eq:objective}
\end{equation}
$\mathcal P_2$ contains all unordered pairs of basis ranks. At $(128,64)$ the fitted coefficient also screens higher-order patterns. BLER is evaluated on all test blocks. A tolerance of $\tau=10^{-4}$ extra nats per fitting label retains at least $99.99\%$ of the optimum penalized geometric-mean pair probability $\exp(-J)$. Section~\ref{sec:execution} identifies the qualifying coefficients.

To bound the coefficient interval, at the stored fit $t_0$ let $|J'(t_0)|\le g_J$, $\mu=1/100$. Log-partition curvature is a softmax variance, hence $J''\ge\mu$. The quadratic lower tangent gives $J(t_0)-\min J\le g_J^2/(2\mu)$~\cite{nesterov2004}. Each $t\in\mathcal T_\tau=\{t:J(t)\le\min J+\tau\}$ satisfies
\begin{equation}
 |t-t_0|\le [g_J+\sqrt{g_J^2+2\mu\tau}]/\mu \label{eq:radius}
\end{equation}
by comparison with $J(t_0)+\tau$. By convexity, an interval qualifies if both endpoint losses are at most $J(t_0)-g_J^2/(2\mu)+\tau$. Two coefficients bracketing $t_0$ give an outer interval if both losses exceed $J(t_0)+\tau$.

This interval bounds the possible winners after screening.
\begin{proposition}[Simultaneous list enclosure]\label{prop:enclose}
Enclose each optional pattern's pre-score by $[l_{\mathcal E},u_{\mathcal E}]$ throughout an interval containing $\mathcal T_\tau$. For $m_0$ slots, denote the $m_0$th smallest lower and upper endpoints by $l_{(m_0)},u_{(m_0)}$. Include the center and singles in both the mandatory and possible sets. Add patterns with $u_{\mathcal E}<l_{(m_0)}$ to the mandatory set and those with $l_{\mathcal E}\le u_{(m_0)}$ to the possible set. Keep the mandatory winner and all possible words ahead of it in deployed cost and tie order. Set $G=1$ if any retained word differs from the label, and zero otherwise. This flag bounds the error indicator of every qualifying screening rule.
\end{proposition}
\begin{proof}
Fewer than $m_0$ rivals can beat or tie a pattern passing the strict test. Any selected score is at most $u_{(m_0)}$, so the output cannot follow the mandatory winner in deployed order. Rounded multiply and add are monotone in the affine argument, with endpoints reversed for a negative slope.
\end{proof}
To test a target at a common $t$, subtract its exact affine pre-score from each rival's, using the stored coefficients. If the smaller endpoint difference exceeds both scores' combined worst-case rounding error, the rival ranks later throughout. Fewer than $m_0$ remaining rivals, counting possible ties, guarantee inclusion.

If its residual bound is at most $\tau$, the fit qualifies and its error indicator $H$ obeys $H\le G$. Pointwise enclosure also covers observation-dependent $t(\bm Y)\in\mathcal T_\tau$ on the same basis and dictionary.

}
{\revcolor
\section{Certifying BLER from Candidate Lists}\label{sec:risk}
Paired decisions locate the training gain and then bound frozen-family BLER relative to ML at the same SNR.

\subsection{Attributing a change in BLER to reachable words}
To attribute the BLER change between early and late outputs $\bm d_0,\bm d_1$, let $\mathcal U$ mean exactly one equals the label. Given $\bm Y,\mathcal U$, their label probabilities are proportional to likelihood. For every observation-defined event $\mathcal B$,
\begin{align}
 &\E\!\left[\mathbb{I}_{\mathcal B}\big(\mathbb{I}_{\{\bm d_0\ne\bm C\}}-\mathbb{I}_{\{\bm d_1\ne\bm C\}}\big)\right] \nonumber\\
 &\qquad=\E\!\left[\mathbb{I}_{\mathcal B}\mathbb{I}_{\mathcal U}
       \frac{\ell_{\bm d_1}-\ell_{\bm d_0}}{\ell_{\bm d_1}+\ell_{\bm d_0}}\right].
 \label{eq:training-change}
\end{align}
Let $\chi$ be the signed block credit in~\eqref{eq:training-change}. It is zero outside $\mathcal U$ and otherwise equals $\tanh[h\sum_i(d_{0,i}-d_{1,i})y_i/\sigma_*^2]$ with physical noise standard deviation $\sigma_*$. Both checkpoints use $\operatorname{fl}(\widehat\sigma^2)$ for the simulated variance, where $\widehat\sigma$ is the simulation noise scale. Enclose each stored observation and gain within one unit in its last place on either side, then round outward at physical variance. Charge reachability when the other dictionary excludes the likelier output and screening when it contains and prefers that word under its own cost and tie rule. Other cases, including uncertain signs, remain unresolved. The three signed means $C_{\rm R},C_{\rm S},C_{\rm U}$ sum to the net reduction $T$. If $T>0$ and $2C_{\rm R}>T$, reachability accounts for over half the gain. Both checkpoints may screen out a third, likelier word. Exhaustive scoring measures the change in the entire dictionary generated from each basis, including its high-order words.

\subsection{Bounding fitted-family BLER against physical ML}
A verified ML error supplies a lower bound on the reference risk. Let $W$ flag a strictly likelier legal rival, and $W_{\mathcal D}$ flag absence or strict defeat of the transmitted word in dictionary $\mathcal D$. The dictionary-restricted decoder $o_{\mathcal D}$ maps each observation $\bm Y$ to the most likely word in $\mathcal D(\bm Y)$ under the physical channel, breaking ties by the smallest message. Its BLER is minimal among decoders $g$ confined to that dictionary, so $R(g)\ge R(o_{\mathcal D})\ge\E W_{\mathcal D}$. Let $G$ be the upper error flag from Proposition~\ref{prop:enclose}. If $\E W_{\mathcal D}>q\E G$ for $q>0$, even exhaustive matched decoding in $\mathcal D$ exceeds $q$ times the BLER of any qualifying rule.

A single pairing of $W$ and $G$ covers deployment choices such as rounding the fitted coefficient to a coarser grid. For measurable $\psi(\bm Y)\in\mathcal T_\tau$, put $g_\psi(\bm Y)=d_{\psi(\bm Y)}(\bm Y)$. Then
\begin{equation}
 \sup_\psi\frac{R(g_\psi)}{R_{\rm ML}}
 \ \le\ \frac{\E G}{\E W},\quad \E W>0.
 \label{eq:classratio}
\end{equation}
Any rule returning a qualifying output almost surely inherits~\eqref{eq:classratio}. At each batch position the output depends only on its own block. Risk averages over messages, noise, gain and positions. For a new implementation or retrained ranker, flag departures from the certified winner set by $A_{\rm out}$ and pair $\max(G,A_{\rm out})$ with $W$ on fresh blocks.

Let $R_{\mathcal D}=R(o_{\mathcal D})$. For any qualifying decoder with risk $R$, suppose $R_{\mathcal D}/R\ge q_{\rm D}>1$ and $R/R_{\rm ML}\le q_{\rm M}$ with $R_{\rm ML}>0$. The fraction of the dictionary's excess BLER removed satisfies
\begin{equation}
 \frac{R_{\mathcal D}-R}{R_{\mathcal D}-R_{\rm ML}}
 \ge \frac{q_{\rm D}-1}{q_{\rm D}-1/q_{\rm M}} .
 \label{eq:excess-removed}
\end{equation}
After division by $R$, the fraction is nondecreasing in $R_{\mathcal D}/R$ and nonincreasing in $R/R_{\rm ML}$. Simultaneous limits cover every qualifying decoder.

\subsection{How much can replacing the fitted coefficient change BLER?}
Let $H$ flag an error at the fitted coefficient. On each interval, Proposition~\ref{prop:enclose} encloses the winners. Its lower error flag is one if the label is absent, its upper flag one if any other word is present. Stop on equal flags. Otherwise bisect through depth eight and keep $[0,1]$ if unresolved. The minimum lower flag $L$ and maximum upper flag $G'$ across the cover satisfy $L\le\mathbb{I}_{\{d_{t(\bm Y)}(\bm Y)\ne\bm C\}}\le G'\le G$ throughout the family.

If $H=G=0$, every coefficient is correct. If $H=G=1$, the fit forces $G'=1$, but $L=1$ requires excluding the label throughout the cover. Thus $H-L$ and $G'-H$ bound the indicators of a repaired and a new error, respectively.

For $n$ independent blocks, let $\bar p$ denote mean event probability. Under $\bar p_{G'}\ge q\bar p_H$, $q\ge1$, the arithmetic--geometric mean inequality (AM--GM)~\cite{waudby2024} gives $\E\prod_i(1-G'_i+qH_i)\le(1-\bar p_{G'}+q\bar p_H)^n\le1$. For identical flags with $c>0$ errors this gives the upper ratio $\alpha^{-1/c}$ at tail probability $\alpha$.

\subsection{Certifying a receiver from partially resolved error events}
For $n$ independent blocks let $X_i,V_i$ be the two error indicators and $\bar p_X,\bar p_V$ their mean probabilities over block positions. Test $\bar p_X\le q\bar p_V$, $q>0$, with
\begin{equation}
 \Lambda(q)=\frac{1}{256}\sum_{k=1}^{256}
 \prod_{i=1}^{n}\big[1+\gamma_k(X_i/q-V_i)\big] .
\label{eq:paired-test}
\end{equation}
Use midpoint stakes $\gamma_k=(k-1/2)/256$. Attention, feature normalization, ranking and scoring operate within each block. Thus the stateless decoder's fixed-position indicators are independent. Risk and loss average equally over the $M$ positions in a complete batch ($M=1$ or 128). Independence and AM--GM give $\E\Lambda(q)\le1$ even for unequal position means. Invert at $1/\alpha$ for a lower limit, swapping flags and reciprocating for the upper. With first-only, second-only and shared counts $(n_{10},n_{01},n_{11})$ the product at stake $\gamma_k$ is $(1+\gamma_k/q)^{n_{10}}(1-\gamma_k)^{n_{01}}[1+\gamma_k(1/q-1)]^{n_{11}}$.

For simultaneous coverage take the exact family flags to be the per-block minimum and maximum errors over qualifying coefficients. These are fixed functions of independent blocks. Refining any sample-selected blocks still bounds a numerator flag $X_i$ below and a denominator flag $V_i$ above. Every nonnegative factor in~\eqref{eq:paired-test} is then at most its exact counterpart on every sample. Under $\bar p_X\le q\bar p_V$, the exact wealth has expectation at most one for the fixed-position average.

To account for noise-scale rounding, write $\mathbb{P}_{\mathrm{sim}}$ and $\mathbb{P}_{\mathrm{phys}}$ for the channel laws at noise scales $\widehat\sigma$ and $\sigma_*$, respectively. Both laws use the same decoder. For ML and checkpoint comparisons, disjoint operating-system draws modeled as independent fair bits generate messages, standard normal Box--Muller samples $Z_i$ and unit-mean exponential Rayleigh power $h^2$. Extend the bit prefixes until $y_i=h(1-2c_i)+\widehat\sigma Z_i$ and $h$ have unique binary64 roundings $\hat y_i,\hat h$. Unresolved blocks take adverse flags. For an LLR error of at most $\epsilon$ in $\ell_1$ norm, verify the rival using guard $g=2\epsilon+10^{-12}(1+\sum_i|L_i|)$ (sum/subtraction factor $<3.0\times 10^{-14}$). A strictly negative upper bound on the cost of a legal rival minus the cost of the transmitted word certifies an ML error.

\emph{Changing average received power.} To certify a range of Rayleigh links from the same blocks, keep the noise variance $\sigma_{\rm n}^2$ and receiver fixed. At mean gain power $b$, the mean received $\EbNzero$ is $b/[2(K/N)\sigma_{\rm n}^2]$. Relative to unit mean power, the density of $h^2$ is weighted by $b^{-1}\exp[-(b^{-1}-1)h^2]$. Given $h$, the observation law and physical ML rule are unchanged. For paired flags $X,V$, let $Z=qX-V$, $q\ge1$. For every $1/2\le b\le1$,
\begin{equation}
 b\,\E_b Z \ \ge\ \E_1\!\left[\exp(-h^2) Z_+-(-Z)_+\right],
 \label{eq:fading-range}
\end{equation}
where $\E_b$ averages at mean power $b$. If $q\E_b X\le\E_b V$ at any power in the range, the right side is nonpositive. One positive lower limit therefore certifies the BLER comparison at every power in the range.
}
{\revcolor
\section{Numerical Results}\label{sec:exp}

Weights and screening coefficients fitted on AWGN stay fixed on Rayleigh.

\subsection{Does training change which words the list can reach?}\label{sec:changes}

\begin{figure*}[!t]\centering
\subfloat[Polar $(64,32)$.]{\includegraphics[width=.498\textwidth]{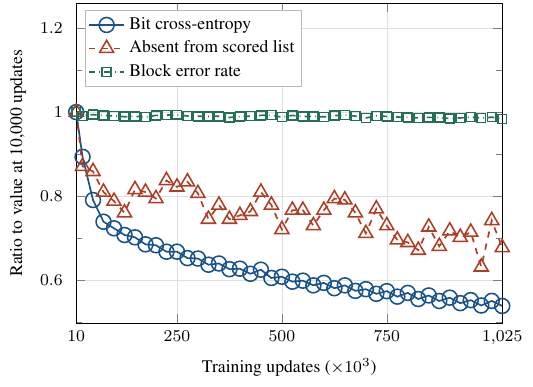}}\hfill
\subfloat[Polar $(128,64)$.]{\includegraphics[width=.492\textwidth]{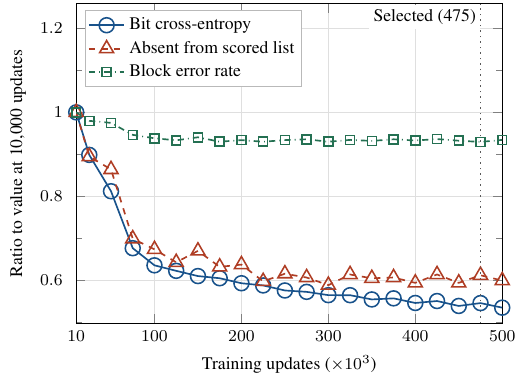}}
\caption{Each curve shows its value relative to 10,000 updates on the same 32,768 AWGN development blocks at 2~dB and $t=1$. A ratio below one indicates improvement. The selected checkpoint is the last point in (a) and the vertical line in (b).}\label{fig:training}
\end{figure*}

Fig.~\ref{fig:training} tracks one run per code. Table~\ref{tab:training-pairs} tests the checkpoint choice of Appendix~\ref{app:training} on fresh blocks.

\begin{table*}[!tb]\centering
\caption{Half-rate AWGN checkpoint comparison on fresh blocks. The early checkpoint is at 10,000 updates and the selected checkpoints are at 1,025,000 and 475,000 for lengths 64 and 128. Each pair decodes the same observations at $t=1$. Absence means the transmitted word is missing. Its reduction is relative to early absence. Intervals have joint 99\% coverage.}\label{tab:training-pairs}
\setlength{\tabcolsep}{0pt}\begin{tabular}{*{7}{C{0.1414\linewidth}}}
\toprule
Length (bits) & $\EbNzero$ (dB) & Blocks & \shortstack{Absent from scored\\list: early / selected} & \shortstack{Block errors\\early / selected} & \shortstack{BLER gap (dB)\\selected vs.\ early} & \shortstack{Reduction in list\\absence (\%)}\\ \midrule
64 & 2 & 65,536 & 612/419 & 5,434/5,380 & $[-0.098,0.008]$ & $[15.00,45.51]$\\
128 & 2 & 65,536 & 1,138/626 & 4,111/3,799 & $[-0.472,-0.222]$ & $[35.71,53.58]$\\
128 & 3 & 65,536 & 64/17 & 619/592 & $[-0.456,0.032]$ & $[31.11,92.84]$\\
\bottomrule\end{tabular}
\end{table*}

Training reduces list absence in all three comparisons and establishes a BLER gain at length 128 and 2~dB.

\begin{table*}[!tb]\centering
\caption{Signed half-rate checkpoint gains at $t=1$ in errors per 1,000 blocks. The last column bounds the share from blocks where the other dictionary excludes the more likely output, with joint 99\% confidence per channel. A negative screening contribution can put the reachability share above 100\%. Unclassified credit is zero in every row. Entries are rounded. A dash marks an unresolved majority. Each row uses 65,536 blocks except length 64 on AWGN (32,768).}\label{tab:training-credit}
\setlength{\tabcolsep}{0pt}
\begin{tabular}{*{7}{C{0.1414\linewidth}}}\toprule
Length (bits) & Channel & $\EbNzero$ (dB) & \shortstack{Net reduction\\$T$} & \shortstack{From reachability\\$C_{\rm R}$} & \shortstack{From screening\\$C_{\rm S}$} & \shortstack{Reachability share\\lower limit (\%)}\\ \midrule
64 & AWGN & 2 & 1.105 & 1.105 & 0.000145 & 59.1\\
128 & AWGN & 2 & 4.430 & 4.334 & 0.097 & 85.9\\
128 & AWGN & 3 & 0.340 & 0.315 & 0.025 & ---\\
64 & Rayleigh & 8 & 0.396 & 0.403 & $-0.007$ & 67.0\\
64 & Rayleigh & 10 & 0.232 & 0.228 & 0.004 & ---\\
128 & Rayleigh & 8 & 1.266 & 1.158 & 0.108 & 64.8\\
128 & Rayleigh & 10 & 0.937 & 0.867 & 0.070 & 63.2\\
\bottomrule\end{tabular}
\end{table*}

All seven sample shares $C_{\rm R}/T$ exceed half at $t=1$ in Table~\ref{tab:training-credit}. The joint limits confirm five. Screening can miss a better third word. Let $x,y$ be the early minus selected error indicators with screened and exhaustive scoring, respectively. The retained gain is $\E y/\E x$. Each checkpoint may use any coefficient in the selected fit interval.

On 65,536 fresh $(128,64)$ blocks per channel, the common fit saves 310 screened and 303 exhaustive errors on AWGN, and 54 and 56 on Rayleigh. For all coefficient pairs, lower limits for $\E x,\E(2y-x)$ per thousand blocks are 3.153, 2.938 at AWGN 2~dB and 0.026, 0.049 at Rayleigh 10~dB (joint 99\%, Appendix~\ref{app:training}). Both positive limits establish majority retention.

\subsection{When does the learned basis meet a target BLER?}\label{sec:offline-basis}

\begin{table}[!tb]\centering
\caption{Offline $(64,32)$ basis, central processing unit (CPU), 128 blocks per call. For a 1.761~dB gap to ML, compare the basis-loss upper limit with each budget lower limit in nats/block. Both budgets first check whether a mode can be missed. Per channel: 8,192 budget and 16,384 loss blocks (joint coverage $\ge98.01\%$).}\label{tab:loss-budget}
\setlength{\tabcolsep}{0pt}\begin{tabular}{*{3}{C{.329\linewidth}}}\toprule
Quantity & AWGN 2~dB & Rayleigh 10~dB\\ \midrule
Network excess loss, sample mean & 1.574107 & 0.274060\\
Basis loss, sample mean & 0.074963 & 0.013356\\
Basis loss, upper limit & 0.097234 & 0.034461\\ \midrule
Modal budget, lower limit & 0.00116 & 0.0413\\
Bit-posterior budget, lower limit & 0.00374 & 0.0488\\
\bottomrule\end{tabular}
\end{table}

Table~\ref{tab:loss-budget} applies~\eqref{eq:channelbudget} to the basis-loss upper limit. Both budgets compare the ML word with the hard decisions. Without two disjoint exchange pairs the mode is reachable on every basis. Otherwise its mass sets the modal price, which bit posteriors can tighten via~\eqref{eq:miss-price}. On Rayleigh, $\lambda=1/2$ gives a BLER margin $(0.0413-0.034461)/2$ above the rounding allowance. Conventional magnitude basis loss exceeds its budget ceiling (0.095 versus 0.094~nats/block, joint 99.4\%). Neither AWGN budget resolves the target.

On 8,192 separate blocks per channel, charging modal mass for possible misses gives 0.581~dB on Rayleigh and 1.948~dB on AWGN. Crediting the best mandatory word tightens these to 0.099 and 0.375~dB, respectively (joint 99\%, Appendix~\ref{app:loss}).

\subsection{Measured BLER across channels and code rates}

\begin{figure*}[!t]\centering
\subfloat[AWGN.]{\includegraphics[width=.490\textwidth]{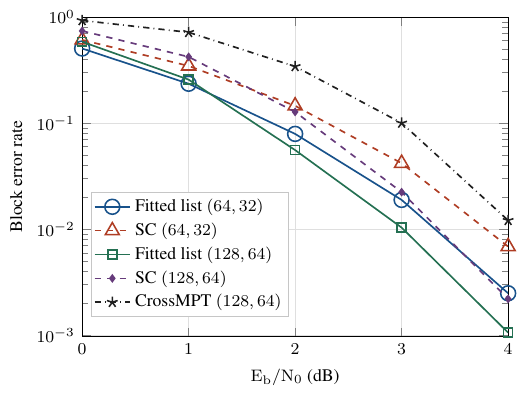}}\hfill
\subfloat[Rayleigh.]{\includegraphics[width=.488\textwidth]{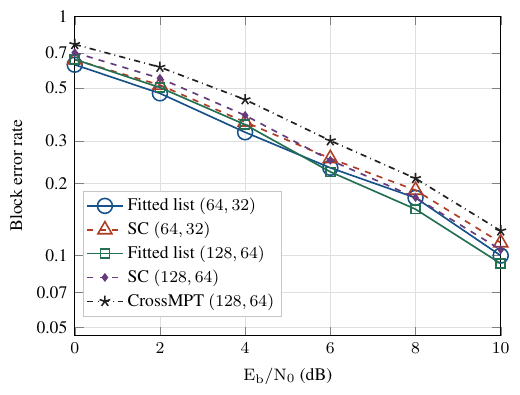}}
\caption{Half-rate message BLER of complete receivers. Direct CrossMPT's codeword decision re-encodes its recovered message. Both use the syndrome. The ranker and direct receiver train at 1--5 and 3--7~dB on AWGN, respectively. On Rayleigh their magnitude inputs are $|L_i|/4$ and $|y_i/h|$. Direct CrossMPT gets no separate gain or variance.}\label{fig:curves}
\end{figure*}

At half rate, attention OSD has lower measured BLER than SC for the same code at every point in Fig.~\ref{fig:curves}. At Rayleigh 10~dB it errs on 204/2,048 and 189/2,048 blocks in length order. Direct CrossMPT compares complete receivers. Section~\ref{sec:matched-controls} isolates ranking and readout.

\begin{figure*}[!t]\centering
\subfloat[AWGN.]{\includegraphics[width=.490\textwidth]{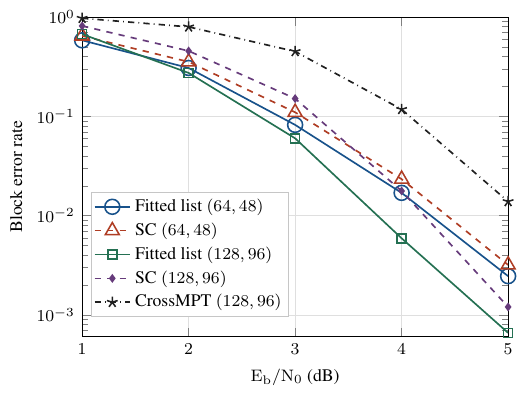}}\hfill
\subfloat[Rayleigh.]{\includegraphics[width=.487\textwidth]{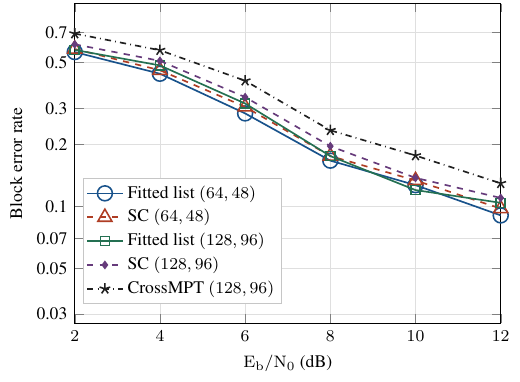}}
\caption{Complete-receiver message BLER at rate $3/4$. Attention OSD scores 397 and 1,497 candidates at lengths 64 and 128, respectively. Direct CrossMPT is the separately trained $(128,96)$ receiver. Both methods use the inputs and training ranges specified for the half-rate curves.}\label{fig:highrate}
\end{figure*}

At rate $3/4$, attention OSD has lower measured BLER than SC for the same code at every point in Fig.~\ref{fig:highrate}.

\subsection{What do reliability ranking and list readout each contribute?}\label{sec:matched-controls}

\begin{table*}[!tb]\centering
\caption{Half-rate block errors on common observations. Each ranking builds its own dictionary using the same flip-pattern rule, scoring budget and attention fit ($t=0.723618,0.688801$ at lengths 64,128, respectively). Only updated-sign BP changes the hard decisions. Conv. OSD uses conventional magnitude ranking.}\label{tab:radio}
\setlength{\tabcolsep}{0pt}\begin{tabular}{*{8}{C{0.123\linewidth}}}
\toprule
Length (bits) & Channel & $\EbNzero$ (dB) & Blocks & Attention & Conv. OSD & BP, original & BP, updated\\ \midrule
64 & AWGN & 2 & 65,536 & 5,369 & 5,478 & 5,500 & 5,529\\
64 & Rayleigh & 10 & 32,768 & 3,198 & 3,212 & 3,214 & 3,215\\
128 & AWGN & 2 & 65,536 & 3,825 & 4,374 & 3,898 & 3,922\\
128 & AWGN & 3 & 262,144 & 2,389 & 2,684 & 2,495 & 2,534\\
128 & Rayleigh & 10 & 65,536 & 6,657 & 6,780 & 6,651 & 6,651\\
\bottomrule\end{tabular}
\end{table*}

In Table~\ref{tab:radio}, attention and conventional magnitude OSD share 5,280, 3,184, 3,625, 2,341 and 6,600 errors in row order. Their paired test resolves all gains except length-64 Rayleigh. At length 128 and AWGN 3~dB, 422 transmitted words enter the list and 37 leave. With 90 additional in-list defeats, the net saving is 295.

On length-128 Rayleigh the BP and attention rankings have similar error counts. With separate fits, attention's upper gaps at AWGN 3~dB are $-0.333$, $-0.047$ and $-0.081$~dB against conventional magnitude, original-sign and updated-sign BP, respectively. At Rayleigh 8 and 10~dB its upper gaps against BP are at most 0.027~dB (joint 99\% per channel, Appendix~\ref{app:training}).

\begin{table*}[!tb]\centering
\caption{Polar $(128,64)$ BLER on 32,768 common blocks per point. The six-receiver trial uses an RTX 4090 graphics processing unit~(GPU) for neural receivers and an i7-13700KF CPU for conventional receivers. GPU clocks synchronize before input transfer and after decoded words return to host. Each visit averages 16 batches of 128. The trials interleave three visits per receiver and alternate six per GPU arm, respectively. BLER and six-receiver times use $t=0.688801,0.944980,0.648549$ for attention, conventional magnitude OSD and original-sign BP, respectively. Both paired GPU arms use $t=0.688801$.}\label{tab:awgn-cost}
\setlength{\tabcolsep}{0pt}\begin{tabular}{*{10}{C{.099\linewidth}}}\toprule
\multirow{3}{*}[-2.65pt]{Receiver} & \multicolumn{3}{c}{BLER (\%)} & \multicolumn{3}{c}{Six-receiver trial (ms/block)} & \multicolumn{3}{c}{Paired GPU trial (ms/block)}\\
\cmidrule(lr){2-4}\cmidrule(lr){5-7}\cmidrule(lr){8-10}
 & AWGN & AWGN & Rayleigh & AWGN & AWGN & Rayleigh & AWGN & AWGN & Rayleigh\\
 & 2 dB & 3 dB & 10 dB & 2 dB & 3 dB & 10 dB & 2 dB & 3 dB & 10 dB\\ \midrule
Bit readout & 44.888 & 15.375 & 14.633 & \multicolumn{3}{c}{---} & \multicolumn{3}{c}{---}\\
Attention & 5.923 & 0.980 & 10.507 & 0.118 & 0.116 & 0.116 & 0.066 & 0.066 & 0.066\\
Conv. OSD & 6.848 & 1.050 & 10.593 & 0.738 & 0.739 & 0.728 & 0.007 & 0.007 & 0.007\\
CrossMPT & 37.482 & 10.214 & 14.014 & 0.116 & 0.107 & 0.107 & \multicolumn{3}{c}{---}\\
BP & 5.981 & 1.010 & 10.486 & 0.880 & 0.850 & 0.834 & \multicolumn{3}{c}{---}\\
SC & 13.580 & 2.481 & 11.722 & 0.077 & 0.076 & 0.078 & \multicolumn{3}{c}{---}\\
SCL-8 & 5.756 & 0.949 & 10.468 & 0.259 & 0.252 & 0.263 & \multicolumn{3}{c}{---}\\
\bottomrule\end{tabular}
\end{table*}

The bit readout flips each channel hard bit with a negative corrected score and recovers the message. Using the same scores for list decoding lowers BLER at all three comparisons in Table~\ref{tab:awgn-cost}. On the same graphics processing unit~(GPU), learning adds 0.059~ms/block over conventional magnitude ranking at 953 scores. Exhaustive conventional OSD scores all 13,229 words directly.

\subsection{Which screening coefficients satisfy the fitting tolerance?}\label{sec:execution}

Table~\ref{tab:qualified-grid} admits 29 and 25 binary16 coefficients. Rounding the fits to $23/32$ and $11/16$ needs five and four fractional bits, respectively. No coarser binary grid intersects the outer interval. Both scalars convert exactly to the scoring precision and inherit~\eqref{eq:classratio} without further blocks.

\begin{table}[H]\centering
\caption{Frozen length-64/128 networks at 1,025,000/475,000 updates with 382/58 original double-error labels, respectively. The last two rows bound excess fitting loss in units of $\tau$ at $t=i/2048$. Values at most one qualify.}\label{tab:qualified-grid}
\setlength{\tabcolsep}{0pt}
\begin{tabular}{*{3}{C{.333\linewidth}}}\toprule
Block length (bits) & 64 & 128\\ \midrule
Fitted $t_0$ (rounded) & 0.723618 & 0.688801\\
Outer left endpoint & 0.716407243 & 0.682665624\\
Outer right endpoint & 0.730870011 & 0.694978558\\
Qualified indices $l$ to $r$ & 1468--1496 & 1399--1423\\
Max.\ upper at $l,r$ & 0.895 & 0.951\\
Min.\ lower at $l-1,r+1$ & 1.024 & 1.015\\
\bottomrule\end{tabular}
\end{table}

\begin{table*}[!b]\centering
\caption{Half-rate BLER gaps at fixed SNR. Full Conv. OSD exhausts the conventional magnitude dictionary. A positive lower limit establishes a penalty for the first search. The two-flip search scores every pair on the fitted list's basis. The last column bounds each qualified rule's BLER relative to the fitted rule at the same SNR, jointly across the five rows.}\label{tab:deployed-target}
\setlength{\tabcolsep}{0pt}\begin{tabular}{*{7}{C{.142\linewidth}}}\toprule
Length (bits) & Channel & $\EbNzero$ (dB) & Test blocks & \shortstack{Full Conv. OSD vs.\\family lower (dB)} & \shortstack{Two flips vs.\\fit lower (dB)} & \shortstack{Family vs. fit\\interval (dB)}\\ \midrule
64 & AWGN & 2 & 32,768 & 0.022 & --- & $[-0.012,0.012]$\\
64 & Rayleigh & 10 & 16,384 & $-0.078$ & --- & $[-0.020,0.020]$\\
128 & AWGN & 2 & 65,536 & 0.404 & 0.230 & $[-0.009,0.009]$\\
128 & AWGN & 3 & 65,536 & 0.228 & $-0.005$ & $[-0.050,0.050]$\\
128 & Rayleigh & 10 & 24,576 & 0.019 & 0.019 & $[-0.012,0.012]$\\
\bottomrule\end{tabular}\end{table*}

\subsection{What changes when the candidate set or coefficient changes?}

In Table~\ref{tab:deployed-target} the 953-word learned list beats exhaustive conventional magnitude OSD at all length-128 points. On the same basis, scoring all 2,081 words within two flips omits higher-order candidates and raises BLER at AWGN 2 and Rayleigh 10~dB. The 3~dB comparison is unresolved. Qualified coefficients keep BLER within $\pm0.050$~dB of the fit across all five points (joint 99\% per column).

All qualified rules err on the same 11,208 of 204,800 blocks as the fit. On the one ambiguous Rayleigh block, at most 887 rivals precede or tie the label throughout the tolerance. It takes a scoring slot and wins (Appendix~\ref{app:direct}).

\begin{table*}[!t]\centering
\caption{Frozen-receiver BLER divided by physical ML BLER at the same SNR, in dB. Length 64 uses single-row CPU ranking and length 128 uses GPU batches of 128. The last column bounds the share of excess BLER removed relative to exhaustive conventional magnitude OSD. A dash marks an unresolved share. ML optimality gives the 0.000~dB floor. Counts refer to original samples. Only the conventional 3~dB bound uses 393,216 fresh blocks (original 0.372~dB). The five family upper bounds have joint 99\% coverage.}\label{tab:execution}
\setlength{\tabcolsep}{0pt}\begin{tabular}{*{8}{C{.124\linewidth}}}\toprule
Length (bits) & Channel & $\EbNzero$ (dB) & Original blocks & \shortstack{Learned family\\upper (dB)} & \shortstack{Full Conv. OSD\\lower (dB)} & \shortstack{SCL-8\\upper (dB)} & \shortstack{Excess removed\\lower (\%)}\\ \midrule
64 & AWGN & 2 & 32,768 & 0.057 & 0.044 & --- & 28.0\\
64 & Rayleigh & 10 & 16,384 & 0.059 & 0.000 & --- & ---\\
128 & AWGN & 2 & 65,536 & 0.376 & 0.682 & 0.152 & 54.0\\
128 & AWGN & 3 & 65,536 & 0.290 & $>0.390$ & 0.129 & 45.4\\
128 & Rayleigh & 10 & 24,576 & 0.107 & 0.068 & 0.097 & 15.2\\
\bottomrule\end{tabular}\end{table*}

\subsection{How close is the trained list decoder to ML?}

Table~\ref{tab:execution} pairs deployed errors with physical ML. On short-code Rayleigh the single-row CPU receiver gives 0.059~dB. The 0.099~dB posterior bound uses the 128-row offline basis of Table~\ref{tab:loss-budget}. For a new ranker the departure test in Section~IV-B checks whether its outputs inherit the family bound. Legal rivals alone certify all five upper gaps within 0.383~dB. Lower bounds against ML use the full trellis.

All family upper bounds meet the illustrative 0.39~dB target. Exhaustive conventional magnitude OSD misses it at both length-128 AWGN points. The 3~dB decision uses fresh blocks with target, direction, size and cutoff 150 fixed in advance. Both decisions and all three SCL-8 bounds hold jointly above 99\%. At 2~dB the fitted list makes 233 more errors than ML in 65,536 blocks.

Original-sign BP meets the long-code Rayleigh target (0.113~dB). Its AWGN bounds of 0.426 and 0.514~dB are inconclusive (Appendix~\ref{app:direct}). Table~\ref{tab:gpu-choice} gives a receiver choice for the two AWGN points. Both attention OSD and SCL-8 meet the ML target. At 2~dB, the family BLER is $[0.085,0.311]$~dB above SCL-8. With 128 blocks per GPU batch, exhaustive conventional magnitude OSD is fastest but exceeds the BLER target. Of the two qualifying implementations, attention OSD takes about 12\% of the SCL-8 time at both SNRs.

\begin{table}[!tb]\centering
\caption{Polar $(128,64)$ on AWGN. Errors count the original 65,536 blocks. Fresh denotes 393,216 additional blocks. The target is 0.39~dB relative to same-SNR ML BLER. GPU times cover host input to host output over six visits, in ms/block for batches of 128. Full OSD scores all 13,229 conventional magnitude words, attention OSD 953.}\label{tab:gpu-choice}
\setlength{\tabcolsep}{0pt}\begin{tabular}{*{7}{C{.1425\linewidth}}}\toprule
\shortstack{SNR\\(dB)} & Receiver & Errors & Target & \shortstack{Mean\\(ms/block)} & \shortstack{Min.\\(ms/block)} & \shortstack{Max.\\(ms/block)}\\ \midrule
2 & Full OSD & 4,300 & Fail & 0.00585 & 0.00548 & 0.00691\\
2 & Attention & 3,784 & Pass & 0.0675 & 0.06620 & 0.06891\\
2 & SCL-8 & 3,619 & Pass & 0.569 & 0.55839 & 0.58207\\ \midrule
3 & Full OSD & 690 & Fail (fresh) & 0.00560 & 0.00543 & 0.00580\\
3 & Attention & 614 & Pass & 0.0677 & 0.06683 & 0.06866\\
3 & SCL-8 & 600 & Pass & 0.573 & 0.55836 & 0.60256\\
\bottomrule\end{tabular}\end{table}

Equation~\eqref{eq:excess-removed} bounds the excess removed on the original blocks (failure $\le5/7500+5/3600$). Across mean Rayleigh SNRs from 7 to 10~dB,~\eqref{eq:fading-range} gives upper gaps of 0.057 and 0.111~dB at lengths 64 and 128. Throughout the range the long-code family beats exhaustive conventional magnitude OSD. SCL-8 stays within 0.093~dB of ML. Direct pairing bounds the family relative to SCL-8 between $-0.069$ and 0.082~dB (seven one-sided bounds, joint 99.3\%).

}
{\revcolor
\section{Conclusion}\label{sec:conclusion}
At a fixed scoring budget, training can lower polar OSD BLER by making more likely words reachable. Each basis flip needed to reach a majority-posterior ML word incurs a distinct loss cost. The resulting channel budget qualifies the tested short-code basis on Rayleigh fading. In the length-128 run, exhaustive scoring retained over half the BLER gain on both channels throughout the final fit tolerance.

The frozen network selects a basis for each block using its LLRs and syndrome. The screening coefficient can stay fixed. The decoder-to-ML BLER ratio stays within 0.39~dB at five half-rate comparisons (joint 99\%). With known block gain and fixed noise variance, the ratio of fading-averaged risks stays within 0.111~dB at every mean Rayleigh SNR from 7 to 10~dB (joint 99.3\%). At length 128 the learned list improves on the complete conventional magnitude dictionary throughout this range. Even scoring every word of that dictionary misses the 0.39~dB target at both AWGN comparisons.
}
{\revcolor
\appendices
\section{Training and paired comparisons}\label{app:training}

Train on 128 zero words per batch at equiprobable AWGN SNRs 1--5~dB (Adam, Xavier, dropout 0.1). Warm to $10^{-4}$ by step 1,000, hold for the first 40\% of 75,000/100,000 steps, decay to $5\times10^{-6}$, then use 50,000-step cosine cycles between $3\times10^{-5}$ and $3\times10^{-6}$. At cycle starts, midpoints and ends use 32,768/16,384 fixed blocks at 2/3~dB. Extend for $\ge1\%$ lower mean loss without a post-midpoint rise or $\ge2\%$ fewer 2~dB errors without more absences (paired two-sided sign $p<0.2$). From step 25,000 select by 2~dB errors then mean loss. High-rate selections are 300,000/200,000 steps in length order.

At $(128,64)$ we extended triples from 24 to 32 weak positions, restricting higher orders to 16 to limit enumeration. On 32,768 AWGN design blocks at 3~dB, screening eight positions tied a second 32-position stage on errors and misses with less work. We froze this design before certification. Add binary32 corrections (TensorFloat-32 disabled) to binary64 LLR magnitudes. Full scores, BP and SCL-8 use binary64. Fit each half-rate scalar on 16,384 AWGN blocks at 2/3~dB in length order. At length 128 the conventional magnitude and two BP fits are 0.944980, 0.648549 and 0.697834 (original then updated signs).

For separately fitted rankings, invert~\eqref{eq:paired-test} in both directions on 131,072 AWGN blocks at 3~dB (cutoff 600, six tests) and 196,608 Rayleigh blocks per point at 8 and 10~dB (4,000, forty tests), jointly 99\% per channel.

Table~\ref{tab:training-pairs} uses 65,536 independent blocks per point, with 5,300/3,635/577 shared errors and 200/418/6 shared omissions. Invert~\eqref{eq:paired-test} at 1,800 on a $10^{-4}$ grid, dividing factors by $1+\gamma(1+1/q)\eta$ for law shift $\eta$ (Appendix~\ref{app:loss}). Absence limits $[l,u]$ give reductions $[100(1-u),100(1-l)]\%$.

Direct CrossMPT uses one million AWGN updates at 3--7~dB (Adam, batch 128, cosine $10^{-4}$ to $5\times10^{-7}$), plus 50,000 for $(128,96)$. Separate 16,384-block AWGN fits give high-rate $t=0.9135,0.8237$ in length order.

Curve and ranking comparisons using seeded streams model their channel draws as independent. For half-rate curves test $\Lambda(1)>44j(j+1)/0.01$ at look $j=1,2,\ldots$ after $2,048j$ blocks and require 100 bit and 100 block errors per receiver (190,464 blocks overall). Cutoffs are 1,200 for separate half-rate Rayleigh tests (16,384 blocks/point), 17,600 for short high-rate Rayleigh versus SC and 9,000 for common-coefficient rankings.

For any two coefficients in the selected fit interval, Section~IV-C bounds $x$ below by $L_0-G'_1$ and $2y-x$ by $2y-G'_0+L_1$. Exhaustive margins exceed the roundoff allowance $2^{-42}\|\widehat{\bm L}\|_1$. For either lower variable $v$ (minimum $s=-1,-3$, respectively), test $\E v\le m$ by mixing products of $1+c(v-m)/(m-s)$ at 128 midpoint stakes $c\in(0,1)$. Nonzero counts at $v=-1,1$ are $(180,490)$ on AWGN and $(63,117)$ on Rayleigh for the first variable. At $v=-2,-1,1,2$ they are $(9,187,482,9)$ and $(3,66,114,8)$ for the second. Invert at 400 and subtract $10^{-9}>6\eta$ from each limit (four tails, joint 99\%).

For either bit readout, the hard word $\hat{\bm c}_{\rm nat}$ in natural order gives an error when $[\hat{\bm c}_{\rm nat}\mathbf F^{\otimes\nu}]_{\mathcal J}\ne\bm u$. Table~\ref{tab:gpu-choice} times all six receiver orders on 2,048 separate blocks per SNR.

AWGN attribution reuses the three ML cohorts. Rayleigh attribution and exhaustive gains use fresh blocks. A majority requires $T>0$ and $\Delta_{\rm cr}=2C_{\rm R}-T>0$. For $T,\Delta_{\rm cr},-O$, $O=C_{\rm S}+C_{\rm U}$, use $\bm v=(1,1,1),(1,-1,-1),(0,-1,-1)$, respectively. In class $j$ set $x_i=\min(v_j\chi_i^-,v_j\chi_i^+)$, zero off $\mathcal U$. Average $\exp(\ell_\gamma)/[1+\gamma(m+10^{-9})]^n$, $\ell_\gamma=\sum_i\log(1+\gamma x_i)$, over $64\gamma=1,2,4,8,16,24,32,40,48,56,60,63$. Independence and the reserve bound expected wealth by one for physical means $\le m$. AWGN protects 520 tests (26 directions, two credits, ten cohorts), $K_0=52{,}000$. Rayleigh protects twelve, $K_0=1,200$.

To read the share limits from Table~\ref{tab:credit-inputs}, choose $s$ so normalized weights $w_\gamma\propto\exp(\ell_\gamma-s\gamma)$ have mean stake $b$. Round $s_{\ell}=\sum w_\gamma\ell_\gamma$ down and $d_{\rm KL}=\sum w_\gamma\log(12w_\gamma)$ up. Weighted AM--GM and log concavity give the log-wealth lower bound $s_{\ell}-d_{\rm KL}-n\log[1+b(m+10^{-9})]$.

\begin{table}[!tb]\centering
\caption{Inputs for half-rate reachability share bounds. Mean stake $b$, weighted log wealth $s_\ell$ and divergence from uniform stakes $d_{\rm KL}$ are scaled by 1,000.}\label{tab:credit-inputs}
\setlength{\tabcolsep}{0pt}\begin{tabular}{*{9}{C{.110\linewidth}}}\toprule
\multicolumn{2}{c}{Channel} & \multicolumn{3}{c}{AWGN} & \multicolumn{4}{c}{Rayleigh}\\
\cmidrule(lr){3-5}\cmidrule(lr){6-9}
\multicolumn{2}{c}{Length $N$} & 64 & 128 & 128 & 64 & 64 & 128 & 128\\
\multicolumn{2}{c}{$\EbNzero$ (dB)} & 2 & 2 & 3 & 8 & 10 & 8 & 10\\ \midrule
\multirow{3}{*}{$T$} & $b$ & 760 & 255 & 772 & 844 & 851 & 376 & 463\\
 & $s_\ell$ & 16162 & 60274 & 8297 & 14487 & 6914 & 21804 & 19498\\
 & $d_{\rm KL}$ & 890 & 2111 & 1065 & 741 & 774 & 1427 & 1241\\ \addlinespace[1pt]
\multirow{3}{*}{$\Delta_{\rm cr}$} & $b$ & 760 & 254 & 729 & 851 & 851 & 369 & 448\\
 & $s_\ell$ & 16155 & 56826 & 5316 & 15536 & 6486 & 16171 & 14757\\
 & $d_{\rm KL}$ & 890 & 2127 & 1159 & 760 & 774 & 1456 & 1287\\ \addlinespace[1pt]
\multirow{3}{*}{$-O$} & $b$ & 948 & 687 & 896 & 926 & 927 & 725 & 766\\
 & $s_\ell$ & $-5$ & $-11040$ & $-4141$ & 252 & $-261$ & $-9613$ & $-7018$\\
 & $d_{\rm KL}$ & 1401 & 1299 & 1097 & 1167 & 1176 & 943 & 953\\
\bottomrule\end{tabular}\end{table}

For each direction, round $\{\exp[(s_{\ell}-d_{\rm KL}-\log K_0)/n]-1\}/b-10^{-9}$ down to $10^{-6}$ precision. Negate the third limit for $O_{\rm hi}$. For $T,\Delta_{\rm cr}>0$, $O\ge0$, inserting $\Delta_{\rm cr,lo},O_{\rm hi}$ in $(\Delta_{\rm cr}+O)/(\Delta_{\rm cr}+2O)$ bounds the share below. For $O<0$ it exceeds one.

\section{Numerical verification of the loss criterion}\label{app:loss}
The two budgets in Table~\ref{tab:loss-budget} share 8,192 blocks per channel. For unresolved blocks, including uncertain hard signs, both use upper modal mass $u^+=1$, lower ML error $e_{\rm ML}^-=0$ and lower price $\Gamma^-=0$. On resolved blocks, if either $\mathcal A$ or $\mathcal A^c$ has fewer than two positions, both prices are infinite. Otherwise the modal price is zero for $u^-\le1/2$ and bounds $4[\log2-h_2(u)]$ from below for $u^->1/2$. The bit-posterior price also takes the maximum with a lower bound from~\eqref{eq:miss-price}. Match the two smallest $p_i^-$ in $\mathcal A^c$ to the two largest $p_e^+$ in $\mathcal A$, taking the smaller downward-rounded pairing sum even at zero modal price. On Rayleigh the margin $\tfrac12(0.0413-0.034461)=0.0034195$ covers deployment error below $3.52\times10^{-9}$.

For SNR $s_{\rm dB}$ in dB put $\sigma_*=10^{-s_{\rm dB}/20}$ and $\epsilon_{\rm mach}=2^{-53}$. On $2^{-20}\le h\le8$, $|n_i|\le12\sigma_*$ and $|y_i|\ge2^{-44}$, binary32 preserves the signs and $|L_i|\le L_{\max}=16(8+12\sigma_*)/\sigma_*^2$. The LLR relative error is at most $\epsilon_L=(1+\epsilon_{\rm mach})^4/(1-\epsilon_{\rm mach})-1$. With $\epsilon_{\rm sum}=128[\epsilon_{\rm mach}\,64L_{\max}(1+\epsilon_L)+2^{-1074}]/(1-128\epsilon_{\rm mach})$, the score allowance $64L_{\max}\epsilon_L+2\epsilon_{\rm sum}<3.500\times 10^{-9}$. The excluded mass is at most $2^{-40}+\exp(-64)\allowbreak+128\exp(-72)\allowbreak+128\times 2^{-44}/(\sigma_*\sqrt{2\pi})<1.01\times 10^{-11}$.

For block ML error lower bound $e_{\rm ML}^-$, round $(\rho-1)e_{\rm ML}^--(u^+-\lambda\Gamma^-)_+$ down on a $2^{-44}$ grid and floor at $L_X=\max\{-1,\min(0,\rho/2-1-\rho^2/(32\lambda))\}$ to get $X^-$. The floor uses charge $8(u-1/2)^2$ for $u>1/2$.

At mean loss $\delta_{\rm loss}$ put $m=\lambda\delta_{\rm loss}>L_X$. Use stakes $\gamma\in\{1/128,1/32,1/8,1/4,1/2,3/4,0.9,0.99\}$ in products of $1+\gamma(X_i^--m)/(m-L_X)$. For each channel, price and $\rho=1.10,1.25,1.50,2.00$, 2,048 pilot blocks select $\lambda=2^k$, $k=-2,\ldots,19$, by projected wealth at 8,192 draws. Subsequent budget and loss samples use independent fresh random bits. Allocate $23/44$ of $0.01/16$ to that multiplier and $1/44$ to each other. AWGN modal/bit-posterior tests use $\lambda=8,4$ at $70{,}400/23$ and 70,400. Both Rayleigh tests use $\lambda=1/2$ at $70{,}400/23$. Bit posteriors reduce the positive part on 364 shared Rayleigh blocks. Since $|\mathcal A|\ge32$, an infeasible match implies at most one disagreement.

For the 128-row CPU basis of Table~\ref{tab:loss-budget}, sort corrected binary64 magnitudes descending with increasing-index ties. For the loss upper bound $U_i$, solve the isotonic min-cut at posterior midpoints, clip to $[\zeta,1-\zeta]$, enforce exchange order and maximize each KL term at its endpoints. Use $\zeta=2^{-30}$ for testing and also $2^{-46}$ for sample means.

For the dual, logits $\theta_k=\log[w_k/(1-w_k)]$ satisfy $\theta_{i_\ell}\le\theta_e$ on each legal exchange $i_\ell\to e$. Choose nonnegative dyadic multipliers with outflow $\le p_{i_\ell}^-$, inflow $\le1-p_e^+$ and net inflow $\varphi_k$. Check $0\le p_k^-+\varphi_k\le p_k^++\varphi_k\le1$. Minimizing with linear term $-(p_k+\varphi_k)\theta_k$ bounds loss below by $\sum_k[h_2(p_k+\varphi_k)-h_2(p_k)]$. Since $h_2'$ decreases, choose $p_k^+$ for $\varphi_k>0$, else $p_k^-$. Mean primal--dual gaps are below $4.60\times10^{-8}$ nats/block.

Round capped $U_i\le64\log2$ up, using 45 if unresolved. All 8,192 budget and 16,384 loss blocks resolved per channel. On the loss blocks test $\E D_{\mathcal I}\ge d_{\rm loss}$ with factors $1+\gamma(d_{\rm loss}-U_i)/(45-d_{\rm loss})$, averaging eight stake products. Each channel reserves $1/400$ for mean basis loss and $1/400$ for exchange-based excess risk. Given the pilots and budgets this stage covers at least 99\%, giving the table joint coverage $\ge0.99^2$. At the printed endpoints reserve $10^{-9}$ downward for loss and upward for budgets. For loss, modal budget and bit-posterior budget, the log mixture wealth exceeds 5.99149, 8.5627 and 11.3216 on AWGN, and 5.99179, 8.0809 and 8.1436 on Rayleigh, respectively.

For the conventional basis, on 98,304 fresh Rayleigh blocks at noise variance 0.1, take $\omega=\mathbb I_{\{u>\theta\Gamma\}}$ for $\theta=0.370,0.372,0.374$ using~\eqref{eq:miss-price}. Bound $Z=\omega u-(1-u)/2$ below and $C=\omega\Gamma$ above. For ambiguous selections take $\omega=0/1$ for $Z/C$, unresolved rows $Z^-=-1/2$, $C^+=2.773$ since finite $\Gamma\le4\log2$. Mix $\gamma=1/16,1/8$ equally in $1+\gamma(Z^--e)$ and $1+\gamma(0.094-e-C^+)$. Scale nominal LLR intervals by $10\widehat\sigma^2$ for the physical posterior. The reserve $e=10^{-9}$ exceeds $2.773\eta$ and $1.5\eta$ for one-block total variation $\eta$ below. At $\theta=0.372$ both reject at 1,200 (six tails, joint 99.5\%).

For conventional basis loss use dual lower bound $x_i$ (zero if unresolved). Equally mix the eight products of $1+\gamma[x_i/(0.095+e)-1]$. Log wealths for $Z,C,x_i$ exceed 22.19, 32.25 and 6.975 (cutoffs 1,200, 1,200 and 1,000 on wealth). Thus loss exceeds 0.095 and every multiplier's budget is at most 0.094~nats/block (joint $\ge99.4\%$).

On 8,192 separate $(64,32)$ blocks per channel the exchange and mandatory-word limits have joint coverage $1-4/400=0.99$. For $\epsilon\ge\|\bm L-\widehat{\bm L}\|_1$ and $\min_i|\widehat L_i|>\epsilon$, round $g=\epsilon+10^{-12}(1+\|\widehat{\bm L}\|_1)$ up. Charge $e_i=\min(u^+,g)$ if $\Gamma^-=\infty$ or $D_{\mathcal I}^+<\Gamma^-$, else $u^+$. For mandatory words $\mathcal M$ charge $u^+[1-\exp(-g-\Delta)]$ with $\Delta=0$ on mode inclusion, else $\min_{\bm w\in\mathcal M}\sum_i\widehat L_i(w_i-c_i^*)+\epsilon$. Use a 256-bit lower enclosure $e_{\rm ML,i}^-\le1-u$. An unresolved input, mode or sign gives $(e_i,e_{\rm ML,i}^-)=(1,0)$ for both methods. Arithmetic failure charges one to that method and zero ML credit to both. All blocks resolved. Invert the mixture of $\prod_i[1+\gamma((\rho-1)e_{\rm ML,i}^--e_i)]$ at 400 on a 0.001 grid. After the $10^{-9}$ reserve, 1.566 and 1.090 pass on AWGN, 1.143 and 1.023 on Rayleigh.

Both laws use divisor $\operatorname{fl}(\sigma_*^2)$ at 2, 3 and 10~dB, one spacing lower at 8~dB. For $\alpha_{\rm v}=\widehat\sigma^2/\sigma_*^2$, Pinsker's inequality bounds block total variation by $\eta=\sqrt{N(\alpha_{\rm v}-1-\log\alpha_{\rm v})/4}<2.0180\times10^{-16}$ at the five ML points. Signed attributions use the same class and physical likelihood and lie in $[-1,1]$, giving drift at most $2\eta<10^{-9}$ including at 8~dB. Each error probability shifts by at most $\eta$, including ML since positive scaling preserves its decision. A ratio upper bound $q$ incurs debit $(1+q)\eta/p_{\rm lb}$, where the weight-eight generator row at index 1 or 26 in length order gives $p_{\rm lb}=\E_h Q(h\sqrt8/\sigma_*)\le R_{\rm ML}$. Here $p_{\rm lb}>3.23\times10^{-5}$, giving debit below $10^{-9}$ for $q\le12$.

\emph{Transferring the loss criterion.}
Given $(\bm y,h)$ the basis is fixed. Subtract the minimum simulated codeword cost from each cost to obtain $t_{\bm c}$. Normalizing $\exp(-\beta t_{\bm c})$ by its codebook sum $Z_\beta$ gives the posterior $\pi_\beta$ for $\beta=1,\alpha_{\rm v}$. Then $\|\partial_\beta\pi_\beta\|_1/2\le\E_\beta t_{\bm c}=(\operatorname{Ent}(\pi_\beta)-\log Z_\beta)/\beta\le K\log2/\beta$, where $\operatorname{Ent}$ is entropy. Integration bounds each mode or bit probability change by $v=K\log2\,|\log\alpha_{\rm v}|$.
Smoothing to $\xi+(1-2\xi)w_i$ preserves order and costs at most $-\log(1-\xi)$ per bit. Target and entropy changes cost at most $v\log[(1-\xi)/\xi]$ and $h_2(v)$. The half predictor bounds $D_{\mathcal I}\le N\log2$. Under either law the per-bit drift is at most these three terms plus $\eta\log2$. At $\xi=2^{-48}$ block debits are below $5.154\times10^{-12}$ on Rayleigh and $3.209\times10^{-12}$ on AWGN.

Positive scaling preserves hard signs, ML words and the set of feasible exchange pairs. Entropy continuity bounds each $J_2$ drift by $4h_2(v)$. Extrema and the positive part are 1-Lipschitz. For $N=64$, budget drift $c h_2(v)+(v+\rho\eta)/\lambda$, $c=4,8$ (modal/paired), is below $3.23\times10^{-13}$ throughout the grid: $\rho\le2$ and $\lambda\ge1/4$.

\section{Numerical verification of the frozen-family bounds}\label{app:direct}

Table~\ref{tab:paired-inputs} gives the paired counts.

\begin{table*}[!tb]\centering
\caption{Final paired counts: first-only, second-only and shared events. Before Rayleigh refinement the long-code family/ML and conventional/family triples were 41/15/2536 and 78/23/2554. Conv. OSD and two flips flag verified failures of the full conventional magnitude and two-flip dictionaries.}\label{tab:paired-inputs}
\setlength{\tabcolsep}{0pt}\begin{tabular}{*{8}{C{.124\linewidth}}}\toprule
Length (bits) & Channel & $\EbNzero$ (dB) & \shortstack{Family,\\witness} & \shortstack{Family,\\exact ML} & \shortstack{Conv. OSD,\\exact ML} & \shortstack{Conv. OSD,\\family} & \shortstack{Two flips,\\fit}\\ \midrule
64 & AWGN & 2 & 18/11/2636 & 18/11/2636 & 90/19/2628 & 95/31/2623 & ---\\
64 & Rayleigh & 10 & 5/1/1575 & 5/1/1575 & 10/8/1568 & 11/13/1567 & ---\\
128 & AWGN & 2 & 263/27/3521 & 263/30/3521 & 832/83/3468 & 711/195/3589 & 353/67/3717\\
128 & AWGN & 3 & 17/0/597 & 16/0/598 & 94/2/596 & 88/12/602 & 21/4/610\\
128 & Rayleigh & 10 & 42/12/2534 & 41/16/2535 & 91/10/2541 & 79/23/2553 & 43/7/2569\\
\bottomrule\end{tabular}\end{table*}

With $\Delta J=J(t)-J(t_0)$ the normalized excess lies in $[\Delta J,\Delta J+50|J'(t_0)|^2]/\tau$, below $3\times10^{-18}$ at both fits. All exterior endpoints satisfy $\Delta J/\tau-1>2.8\times10^{-7}$ (256 bits, expansion below $10^{-9}$). The fits are 0.7236177182576807 and 0.6888009727787029. Round products and sums separately in binary64, within then across bytes in coordinate order, with smallest-message ties.

A rival $\bm v$ beats label $\bm c$ if $\sum_{i\in\mathcal V}(c_i-v_i)\hat y_i>\sum_{i\in\mathcal V}\operatorname{ulp}(\hat y_i)$ in dyadic arithmetic with $\mathcal V=\{i:c_i\ne v_i\}$. The common gain is positive. Dictionary flags count absence or strict defeat.

For physical ML the adjacent binary64 values $a_i^-,a_i^+$ on either side of the rounded $(1-2c_i)\hat y_i$ bracket the exact signed observation. Set $l_i=\lfloor2^{30}a_i^-\rfloor$, $u_i^{\rm grid}=\lceil2^{30}a_i^+\rceil$ with total width $V=\sum_i(u_i^{\rm grid}-l_i)$. Read natural column indices from the time-index bits $(5,4,2,3,1,0)$ or $(6,4,5,2,3,1,0)$, least significant first, in length order. In binary minimal-span form the state stores row coefficients spanning the cut. Choose new coefficients, emit the binary column sum and drop ended rows. Distinct row starts keep a zero-output prefix at state zero because the earliest selected row emits one.

Track prefixes containing a one. At each column $i$ also extend the zero prefix by legal edges emitting one. An edge emitting $z$ adds $zl_i$. In traversal order, prune cost $v$ if $v+\sum_{k>i}\min(0,l_k)>0$. Shared suffixes justify keeping each state's minimum. At state zero the minimizing path followed by zeros costs at most $v+V$. A negative upper cost proves ML error. At termination an empty list or positive minimum proves correctness. Intervals containing zero are unresolved. Peak states number 512 and 524,288 in length order. The 65,536 long-code AWGN labels at 2~dB took 816 CPU-seconds (median 60,616.5 transitions/block). Exactly 2,647, 1,576, 3,551, 598 and 2,551 blocks incur ML errors in table order.

Invert~\eqref{eq:paired-test} on a $10^{-5}$ grid with $10^{-9}$ transfer reserve and outward dB rounding. Cutoffs are 7,500 for witness and conventional/family tests, 300 for two flips, and 3,600 for five family and five conventional limits against exact ML. For length-128 AWGN at 2~dB the reciprocal ML/family lower limit from $(30,263,3521)$ rounds up to 0.376~dB.

On 393,216 fresh AWGN 3~dB blocks the conventional magnitude dictionary misses 648 labels and strictly beats 3,469 others. These are exactly the exhaustive GPU errors. Pairing $W_{\mathcal D}$ with trellis ML gives $(525,24,3592)$. At $q=10^{0.039}+10^{-9}$, $\log\Lambda(q)\approx23.88>\log150$.

All 11,208 fit errors have $L=1$. Flips 49, 44 and 32 give the ambiguous Rayleigh label. Its complete binary64 cost beats every dictionary rival by at least 6.609, although an outside word wins. At depth eight $(L,H,G',\mathrm{ML\ error})=(0,0,1,1)$. Bounds $|a_{\mathcal E}|<18$, $|b_{\mathcal E}|<19$, $0<t<1$ limit product and sum errors to $2^{-49},2^{-48}$. Of 13,163 rivals, 12,276 trail by $>0.00924$ at both endpoints (guard $2^{-46}$). At $1399/2048$ exactly 887 lead with no tie (minimum separation $>0.0002938$). This refines the depth-eight 0.109~dB bound by Section~IV-D. For the fit intervals test $1+0.99(qH-G')$ and $1+0.99(qL-H)$ products at 1,000.

In long-code table order, original-sign BP/ML gives $(296,37,3514)$, $(36,3,595)$, $(36,11,2540)$ (cutoff 60,000 for seven receivers at three points). SCL-8/ML gives $(90,22,3529)$, $(2,0,598)$, $(29,7,2544)$ (GPU on AWGN, CPU on Rayleigh). At AWGN 2~dB the family/SCL-8 counts $(269,104,3515)$ in 65,536 blocks give $[0.085,0.311]$~dB using cutoff 18,000 in each direction. Joint failure for nine SCL, ten ML and one fresh test is at most $9/18000+{}\allowbreak10/3600+{}\allowbreak1/150$.

For~\eqref{eq:fading-range} set $w=\exp(-h^2)$ at the upper gain neighbor. For paired flags $(X,V)$ record the downward-rounded first-only and shared sums of $w$, then the second-only count. With exact ML error as $X$ and depth-eight $G'$ as $V$, the triples are $(0.914,1489.830,5)$ and $(13.516,2399.064,41)$ in length order. For $(W_{\mathcal D},G')$ they are $(9.664,1482.488,13)$ and $(69.642,2415.281,23)$, giving family/conventional dictionary at most 0.076~dB at length 64 and strictly below 0~dB at length 128. With $S_8$ the long-code SCL-8 error flag, $(\mathrm{ML\ error},S_8)$, $(S_8,G')$ and $(L,S_8)$ give $(6.345,2406.235,29)$, $(34.250,2398.132,42)$ and $(36.876,2398.132,38)$. The latter two bound both directions against SCL-8. Log concavity weights $\log(1+\gamma_k q)$, $\log[1+\gamma_k(q-1)]$ and $\log(1-\gamma_k)$, respectively. Subtract $n\log(1+10^{-9}\gamma_k)$ per log product for $(q+1)\eta$, $1\le q\le2$. Any violating power gives expected wealth at most one. Seven tests at 1,000 give at least 99.3\% joint coverage.
}


\begin{thebibliography}{10}
\providecommand{\url}[1]{#1}
\csname url@samestyle\endcsname
\providecommand{\newblock}{\relax}
\providecommand{\bibinfo}[2]{#2}
\providecommand{\BIBentrySTDinterwordspacing}{\spaceskip=0pt\relax}
\providecommand{\BIBentryALTinterwordstretchfactor}{4}
\providecommand{\BIBentryALTinterwordspacing}{\spaceskip=\fontdimen2\font plus
\BIBentryALTinterwordstretchfactor\fontdimen3\font minus
  \fontdimen4\font\relax}
\providecommand{\BIBforeignlanguage}[2]{{%
\expandafter\ifx\csname l@#1\endcsname\relax
\typeout{** WARNING: IEEEtran.bst: No hyphenation pattern has been}%
\typeout{** loaded for the language `#1'. Using the pattern for}%
\typeout{** the default language instead.}%
\else
\language=\csname l@#1\endcsname
\fi
#2}}
\providecommand{\BIBdecl}{\relax}
\BIBdecl

\bibitem{fossorier1995}
M.~P.~C. Fossorier and S.~Lin, ``Soft-decision decoding of linear block codes
  based on ordered statistics,'' \emph{IEEE Trans. Inf. Theory}, vol.~41,
  no.~5, pp. 1379--1396, 1995.

\bibitem{alnawayseh2012}
S.~E.~A. Alnawayseh and P.~Loskot, ``Ordered statistics-based list decoding
  techniques for linear binary block codes,'' \emph{EURASIP J. Wireless Commun.
  Netw.}, vol. 2012, no.~1, 2012, art. no. 314.

\bibitem{li2023deep}
G.~Li and X.~Yu, ``Deep learning based enhancement of ordered statistics
  decoding of short {LDPC} codes,'' arXiv:2307.06575v3, 2024.

\bibitem{li2023impact}
G.~Li and X.~Yu, ``The impact when neural min-sum variant meets ordered
  statistics decoding of {LDPC} codes,'' arXiv:2310.07129v2, 2024.

\bibitem{mogilevsky2021}
G.~Mogilevsky and D.~Burshtein, ``Belief propagation list ordered statistics
  decoding of polar codes,'' arXiv:2102.07994v1, 2021.

\bibitem{choukroun2022}
Y.~Choukroun and L.~Wolf, ``Error correction code transformer,'' in \emph{Adv.
  Neural Inf. Process. Syst.}, vol.~35, 2022, pp. 38\,695--38\,705.

\bibitem{park2025}
S.-J. Park, H.-Y. Kwak, S.-H. Kim, Y.~Kim, and J.-S. No, ``{CrossMPT}:
  Cross-attention message-passing transformer for error correcting codes,'' in
  \emph{Proc. Int. Conf. Learn. Represent. (ICLR)}, vol. 2025, 2025, pp.
  56\,710--56\,728.

\bibitem{arikan2009}
E.~Ar{\i}kan, ``Channel polarization: A method for constructing
  capacity-achieving codes for symmetric binary-input memoryless channels,''
  \emph{IEEE Trans. Inf. Theory}, vol.~55, no.~7, pp. 3051--3073, 2009.

\bibitem{tal2015}
I.~Tal and A.~Vardy, ``List decoding of polar codes,'' \emph{IEEE Trans. Inf.
  Theory}, vol.~61, no.~5, pp. 2213--2226, 2015.

\bibitem{bartlett2006}
P.~L. Bartlett, M.~I. Jordan, and J.~D. McAuliffe, ``Convexity, classification,
  and risk bounds,'' \emph{J. Amer. Statist. Assoc.}, vol. 101, no. 473, pp.
  138--156, 2006.

\bibitem{bach2017structure}
A.~Osokin, F.~Bach, and S.~Lacoste-Julien, ``On structured prediction theory
  with calibrated convex surrogate losses,'' in \emph{Adv. Neural Inf. Process.
  Syst.}, vol.~30, 2017, pp. 302--313.

\bibitem{agarwal2014ranking}
S.~Agarwal, ``Surrogate regret bounds for bipartite ranking via strongly proper
  losses,'' \emph{J. Mach. Learn. Res.}, vol.~15, no.~49, pp. 1653--1674, 2014.

\bibitem{wu2007ordered}
Y.~Wu and C.~N. Hadjicostis, ``Soft-decision decoding using ordered recodings
  on the most reliable basis,'' \emph{IEEE Trans. Inf. Theory}, vol.~53, no.~2,
  pp. 829--836, 2007.

\bibitem{yue2021revisit}
C.~Yue, M.~Shirvanimoghaddam, B.~Vucetic, and Y.~Li, ``A revisit to ordered
  statistics decoding: Distance distribution and decoding rules,'' \emph{IEEE
  Trans. Inf. Theory}, vol.~67, no.~7, pp. 4288--4337, 2021.

\bibitem{yue2022linear}
C.~Yue, M.~Shirvanimoghaddam, G.~Park, O.-S. Park, B.~Vucetic, and Y.~Li,
  ``Linear-equation ordered-statistics decoding,'' \emph{IEEE Trans. Commun.},
  vol.~70, no.~11, pp. 7105--7123, 2022.

\bibitem{yue2025guesswork}
C.~Yue, C.~She, B.~Vucetic, and Y.~Li, ``The guesswork of ordered statistics
  decoding: Guesswork complexity and decoder design,'' \emph{IEEE Trans. Inf.
  Theory}, vol.~71, no.~6, pp. 4167--4192, 2025.

\bibitem{li2026hybrid}
G.~Li and X.~Yu, ``Neural-model-augmented hybrid {NMS-OSD} decoders for
  near-{ML} in short block codes,'' \emph{J. Wireless Commun. Netw.}, vol.
  2026, no.~1, 2026, art. no. 106.

\bibitem{brualdi1969bases}
R.~A. Brualdi, ``Comments on bases in dependence structures,'' \emph{Bull.
  Austral. Math. Soc.}, vol.~1, no.~2, pp. 161--167, 1969.

\bibitem{ma2024guessing}
X.~Ma, ``Guessing what, noise or codeword?'' in \emph{Proc. IEEE Inf. Theory
  Workshop (ITW)}, 2024, pp. 460--465.

\bibitem{yuan2025soscl}
P.~Yuan, K.~R. Duffy, and M.~M{\'e}dard, ``Soft-output successive cancellation
  list decoding,'' \emph{IEEE Trans. Inf. Theory}, vol.~71, no.~2, pp.
  1007--1017, 2025.

\bibitem{nesterov2004}
Y.~Nesterov, \emph{Introductory Lectures on Convex Optimization: A Basic
  Course}, ser. Applied Optimization.\hskip 1em plus 0.5em minus 0.4em\relax
  Springer, 2004, vol.~87.

\bibitem{ndiaye2017}
E.~Ndiaye, O.~Fercoq, A.~Gramfort, and J.~Salmon, ``Gap safe screening rules
  for sparsity enforcing penalties,'' \emph{J. Mach. Learn. Res.}, vol.~18, no.
  128, pp. 1--33, 2017.

\bibitem{angelopoulos2025ltt}
A.~N. Angelopoulos, S.~Bates, E.~J. Cand{\`e}s, M.~I. Jordan, and L.~Lei,
  ``Learn then test: Calibrating predictive algorithms to achieve risk
  control,'' \emph{Ann. Appl. Statist.}, vol.~19, no.~2, pp. 1641--1662, 2025.

\bibitem{forney1994trellis}
G.~D. Forney, Jr., ``Dimension/length profiles and trellis complexity of linear
  block codes,'' \emph{IEEE Trans. Inf. Theory}, vol.~40, no.~6, pp.
  1741--1752, 1994.

\bibitem{bahl1974optimal}
L.~R. Bahl, J.~Cocke, F.~Jelinek, and J.~Raviv, ``Optimal decoding of linear
  codes for minimizing symbol error rate,'' \emph{IEEE Trans. Inf. Theory},
  vol.~20, no.~2, pp. 284--287, 1974.

\bibitem{etsi38212v1760}
{ETSI}, ``{5G; NR; Multiplexing and Channel Coding},'' European
  Telecommunications Standards Institute, Technical Specification ETSI TS 138
  212 V17.6.0, Oct. 2023, 3GPP TS 38.212 version 17.6.0 Release 17.

\bibitem{ayer1955}
M.~Ayer, H.~D. Brunk, G.~M. Ewing, W.~T. Reid, and E.~Silverman, ``An empirical
  distribution function for sampling with incomplete information,'' \emph{Ann.
  Math. Statist.}, vol.~26, no.~4, pp. 641--647, 1955.

\bibitem{jordan2022isotonic}
A.~I. Jordan, A.~M{\"u}hlemann, and J.~F. Ziegel, ``Characterizing the optimal
  solutions to the isotonic regression problem for identifiable functionals,''
  \emph{Ann. Inst. Statist. Math.}, vol.~74, no.~3, pp. 489--514, 2022.

\bibitem{waudby2024}
I.~Waudby-Smith and A.~Ramdas, ``Estimating means of bounded random variables
  by betting,'' \emph{J. Roy. Statist. Soc. Ser. B}, vol.~86, no.~1, pp. 1--27,
  2024.

\end{thebibliography}
\end{document}